\documentclass[aps,prd,reprint,twocolumn,floatfix,nofootinbib,superscriptaddress]{revtex4-2}

\usepackage{amsmath,amssymb,graphicx,booktabs,xcolor}
\usepackage[hidelinks]{hyperref}

\begin{document}

\title{Thermal Higgs Effects in ALP Cogenesis}

\author{Kwang Sik Jeong}
\email{ksjeong@pusan.ac.kr}
\affiliation{Department of Physics, Pusan National University, Busan 46241, Korea}
\affiliation{School of Physics, Korea Institute for Advanced Study, Seoul 02455, Korea}

\author{Junbeom Park}
\email{jbp618@pusan.ac.kr}
\affiliation{Department of Physics, Pusan National University, Busan 46241, Korea}
\date{December 21, 2026}

\begin{abstract}
 
We show that thermal Higgs fluctuations can allow an
axionlike particle (ALP) coupled to the Higgs field and
the electroweak anomaly to account for both dark matter
and the baryon asymmetry without additional dissipation.
At high temperatures, the Higgs-induced thermal potential
makes the effective ALP mass approximately proportional
to temperature, advancing the onset of primordial
oscillations.
If oscillations begin in this regime and subsequently
evolve adiabatically with negligible dissipation,
the primordial relic abundance is independent of the
zero-temperature ALP mass at leading order for fixed
decay constant, initial misalignment angle, and relative
potential parameters.
For representative sub-eV masses, the primordial
abundance is reduced by a factor of several tens
compared with the case without the thermal contribution.
For a nontrivial relative phase between the Higgs-dependent
and Higgs-independent ALP potential terms, thermal Higgs
fluctuations and the Higgs condensate shift the potential
minimum as the Universe cools.
The slow motion of the ALP following the minimum
near sphaleron freeze-out drives spontaneous electroweak
baryogenesis.
Our estimates indicate that both observed abundances
can be obtained for a photophobic ALP with a mass
around $0.1\,{\rm eV}$, a decay constant of a few times
$10^{13}\,{\rm GeV}$, and an electroweak anomaly scale
around $5\times10^5\,{\rm GeV}$, with an initial
misalignment angle of a few tenths.
In addition, ALP--Higgs mixing induces a Yukawa force with a
micrometer-scale range, and thermally produced ALPs
contribute $\Delta N_{\rm eff}\simeq0.04$ while
relativistic. 

\end{abstract}

\maketitle

\section{Introduction}\label{sec:intro}

Axionlike particles (ALPs) can provide a common origin
for dark matter and the baryon asymmetry of the Universe.
Their coherent oscillations can account for cold dark
matter~\cite{PreskillWiseWilczek,AbbottSikivie,DineFischler},
while a time-dependent ALP background can generate
a baryon asymmetry through anomalous
interactions~\cite{CohenKaplan87,CohenKaplan88,DeSimoneKobayashi}.
In the Standard Model (SM), electroweak sphaleron
processes violate baryon plus lepton number and
become strongly suppressed as the Higgs condensate
develops~\cite{KRS,DRT}.
For an ALP coupled to the electroweak anomaly, a
slowly varying ALP velocity can induce a nonzero
equilibrium baryon density.
The baryon asymmetry generated near sphaleron
freeze-out can survive as sphaleron processes
become inefficient.
Such spontaneous baryogenesis does not
require a first-order electroweak phase transition.

The coupling of the ALP to the Higgs bilinear gives
rise to a temperature-dependent contribution to the
ALP potential.
For a nontrivial relative phase between this contribution
and the Higgs-independent potential term, both thermal
Higgs fluctuations and the Higgs condensate shift the
minimum of the ALP potential as the Universe cools.
ALP cogenesis associated with the Higgs condensate was
studied in Ref.~\cite{ImJeongLee}. 
In that scenario, thermal friction from a hidden gauge
sector suppresses the primordial ALP oscillations to
avoid overproduction of dark matter.
The relic abundance then arises predominantly from
oscillations excited during the electroweak crossover.
The effects of thermal friction on axion dark matter
production through the misalignment mechanism have
also been studied in
Refs.~\cite{PapageorgiouQuilezSchmitz,ChoiImKimSeong}.

In this work, we show that thermal Higgs fluctuations can
suppress the primordial ALP abundance sufficiently to allow
ALP cogenesis without additional dissipation.
At high temperatures, thermal Higgs fluctuations induce
a contribution to the ALP potential that scales
approximately as $T^2$~\cite{HarigayaWang,JeongJKPS}.
When this contribution dominates, the effective ALP
mass is nearly proportional to temperature.
If primordial oscillations begin in this regime, the
oscillation temperature is higher than in the absence
of thermal Higgs fluctuations, leading to a smaller
primordial ALP yield.
The oscillation temperature is then approximately
proportional to the vacuum ALP mass for given relative
potential parameters. 
For a fixed decay constant $F$ and initial misalignment
angle $\Delta\theta_i$ relative to the high-temperature
potential minimum, the primordial ALP yield is
approximately inversely proportional to the vacuum
ALP mass if the subsequent evolution is adiabatic
and dissipation is negligible.
The primordial relic abundance is thus independent of
the ALP mass at leading order.
For ALP masses of order $0.1\,{\rm eV}$, the primordial
abundance is reduced by a factor of several tens
compared with the case where the thermal contribution
is neglected, keeping the vacuum ALP potential and
initial misalignment angle fixed.
At fixed $F$, the initial misalignment angle required
to produce the observed dark matter abundance is
correspondingly several times larger and can reach
a few tenths.

Primordial ALP oscillations can account for the observed
dark matter abundance, while the slow motion of the ALP
following the potential minimum near sphaleron freeze-out
generates a baryon asymmetry.
Oscillations induced by the motion of the minimum
during the electroweak crossover are suppressed in
the adiabatic limit.
The contribution of ALP oscillations to the final
baryon asymmetry is suppressed when the oscillation
period is short compared with the time scale of sphaleron
freeze-out.

Baryon production is enhanced when the Higgs-dependent
and Higgs-independent contributions to the ALP potential
are comparable in size near sphaleron freeze-out.
If either contribution dominates, the position of the minimum
is largely fixed by its phase and responds only weakly to
a fractional change in the Higgs bilinear. 
While the baryon yield depends mainly on the velocity
of the potential minimum near sphaleron freeze-out,
the induced oscillations are sensitive to variations
in this velocity on the ALP oscillation time scale.
To describe these effects, we employ the renormalized
thermal expectation value of the Higgs bilinear obtained
from lattice results for the electroweak crossover~\cite{DR}
and their perturbative matching to the four-dimensional
theory~\cite{LM}.
We also use the sphaleron rate determined by lattice
simulations~\cite{DRT}.

The motion of the potential minimum is driven by
cosmological cooling, and its angular velocity is
typically of order the Hubble rate.
The equilibrium baryon yield is proportional to $F/f$
times the ALP angular velocity in units of the temperature,
where $f$ denotes the electroweak anomaly scale.
Since the Hubble rate is much smaller than the
temperature near sphaleron freeze-out, successful
baryogenesis requires $f$ to be much smaller than the
ALP decay constant $F$.
The required coupling to the electroweak anomaly
generally implies an ALP--photon coupling subject
to stringent stellar cooling constraints.
We therefore consider a photophobic ALP, for which the
electromagnetic anomaly vanishes~\cite{CraigHookKasko}.
Radiatively induced couplings to SM fermions still impose
a lower bound on $f$ that depends on the anomaly matching
scale.

When the primordial oscillations dominate the dark
matter abundance and the slow motion of the ALP
determines the baryon asymmetry, the two abundance
conditions fix $F|\Delta\theta_i|$ and $F/f$, respectively,
at leading order for given relative potential parameters.
The ALP mass range in this regime is instead constrained
by the cosmological evolution and laboratory searches.
For lighter ALPs, the evolution through the electroweak
crossover becomes less adiabatic, and the induced
oscillations can overproduce dark matter even in the
absence of an initial misalignment.
Requiring primordial-oscillation dominance thus places
a lower bound on the ALP mass.
At fixed $F$ and relative potential parameters, a larger
ALP mass implies a larger ALP-dependent contribution
to the Higgs mass parameter and a larger ALP--Higgs
mixing angle.
The requirement of a SM-like electroweak crossover
limits the mass range from above, while laboratory
searches for Yukawa forces provide an independent
constraint.

Our mechanism differs from thermal misalignment induced
by a linear coupling between a scalar field and the
Higgs bilinear~\cite{BatellGhalsasiRai}, where thermal
effects can generate the field misalignment itself.
In our case, thermal effects reduce the abundance from
a primordial misalignment by advancing the onset of
oscillations.
A similar effect of a Higgs-induced thermal mass
has been studied for spectator scalar dark
matter~\cite{HenrichMambriniOlive}.
The slow ALP motion responsible for baryogenesis
in our scenario is induced by the shift of its potential
minimum rather than by an initial rotation of the ALP
field as in kinetic-misalignment
cogenesis~\cite{CoHarigaya,CoHallHarigaya}.
ALP-induced baryogenesis during a first-order electroweak
phase transition has also been studied~\cite{HarigayaWang,JeongJungShin,JeongJungShin2020},
including a scenario in which the ALP also accounts
for dark matter~\cite{BhandariMannaSil}.

Our estimates using smooth profiles for the Higgs bilinear
indicate that ALP cogenesis can be realized for a
photophobic ALP with a mass around $0.1\,{\rm eV}$,
a decay constant of a few times $10^{13}\,{\rm GeV}$,
and an electroweak anomaly scale around
$5\times10^5\,{\rm GeV}$.
The associated Yukawa force has a micrometer-scale range
and can be probed by laboratory searches for deviations
from Newtonian gravity.
ALPs are also produced thermally through electroweak
interactions, giving a contribution to the effective
number of relativistic species that may be probed by
future CMB measurements.

This paper is organized as follows.
In Sec.~\ref{sec:dm}, we examine the cosmological evolution
of the Higgs-coupled ALP and calculate its relic abundance.
In Sec.~\ref{sec:cogenesis}, we calculate the baryon asymmetry
and derive the conditions for ALP cogenesis.
Section~\ref{sec:implications} discusses the phenomenological
and cosmological implications of the scenario and examines
its theoretical consistency.
Our conclusions are presented in Sec.~\ref{sec:conclusions}.

\section{Higgs-Coupled Axionlike Dark Matter}\label{sec:dm}
 
\subsection{Effective potential in the Higgs plasma}

The coupling of an ALP $\phi$ to the Higgs doublet $H$
is described by the scalar potential
\begin{align}
 V(H,\theta)={}&\lambda(H^\dagger H)^2
 -\Big( \mu^2+M^2\cos(\theta-\alpha) \Big) H^\dagger H
 \notag\\
 &-\Lambda^4\cos\theta,
 \label{eq:tree}
\end{align}
with $\theta\equiv\phi/F$, where $F$ denotes the
ALP decay constant.
The Higgs-dependent contribution to the ALP
potential can arise from a hidden confining gauge
sector with Higgs-coupled fermions, as in the
cosmological relaxion mechanism
\cite{ImJeongLee,GrahamKaplanRajendran,JeongJungShin},
while the Higgs-independent contribution may
originate from another confining gauge sector.
Independent sources of explicit ALP shift-symmetry
breaking allow a nontrivial relative phase $\alpha$
between the two potential terms, providing a
source of CP violation.
In contrast, a Higgs-independent potential generated
solely through the ALP--Higgs interaction cannot
introduce an independent CP-violating phase.

We consider the regime
\begin{equation}
 F\gg v,\qquad M^2\ll\lambda v^2,
 \label{eq:modelassumptions}
\end{equation}
where $v\simeq246\,{\rm GeV}$ is the Higgs vacuum
expectation value and $\lambda$ is the Higgs quartic
coupling.
The latter condition allows us to treat the ALP-dependent
contribution to the Higgs mass parameter as a perturbation,
so that the electroweak crossover proceeds approximately
as in the SM.

At finite temperature, the free energy of the SM plasma
depends on the ALP field through its coupling to the
Higgs bilinear.
To leading order in $M^2$, the Higgs bilinear can be
replaced by its thermal expectation value evaluated in
the SM plasma~\cite{HarigayaWang,JeongJKPS}.
The resulting effective ALP potential is given by
\begin{equation}
 V_\phi(\theta,T)
 =-\Lambda^4\Big( 
 \cos\theta+\epsilon C_H(T)\cos(\theta-\alpha)
 \Big),
 \label{eq:potential}
\end{equation}
where
\begin{equation}
 \epsilon\equiv\frac{M^2v^2}{2\Lambda^4}
 \label{eq:definitions}
\end{equation}
characterizes the relative strength of the Higgs-dependent
and Higgs-independent contributions to the vacuum
ALP potential.

The temperature dependence of the ALP potential is encoded
in $C_H(T)$, the renormalized thermal expectation value
of the Higgs bilinear in units of $v^2/2$, with the vacuum
normalization fixed by $C_H(0)=1$.
It incorporates both the Higgs condensate and thermal
fluctuations.
For the high-temperature ALP evolution, we write
\begin{equation}
 C_H(T) = \kappa_H(T)\frac{T^2}{3v^2}
\simeq
 \left(1-\frac{3}{\pi}\frac{m_{H,\rm th}(T)}{T}\right)
 \frac{T^2}{3v^2},
 \label{eq:higgsbilinear}
\end{equation}
where $m_{H,\rm th}(T)$ is the Higgs thermal mass,
determined mainly by the electroweak gauge, Higgs
quartic, and top Yukawa couplings.
The zero-temperature Higgs mass parameter is neglected
in this approximation.
Evaluating the SM couplings at $\mu=T$ using the
one-loop renormalization group equations~\cite{ButtazzoEtAl},
we obtain the high-temperature approximation
\begin{equation}
 C_H(T)\simeq
 \left(0.18+0.0043\ell-0.00025\ell^2\right)
 \frac{T^2}{v^2},
 \label{eq:higgsrunning}
\end{equation}
where $\ell\equiv\ln(T/10^5\,{\rm GeV})$.
This fit reproduces the result obtained from
Eq.~\eqref{eq:higgsbilinear} to within a few percent
over the temperature range
$200\,{\rm GeV}\lesssim T\lesssim10^7\,{\rm GeV}$.


The Higgs-induced thermal potential does not require the ALP
itself to be in thermal equilibrium.
Even if relativistic ALPs thermalize through anomalous
interactions, their thermal fluctuations suppress the
coefficients of the periodic ALP potential terms by a
fractional amount of order $T^2/(24F^2)$~\cite{JeongJungShin,HarigayaWang},
which is negligible for $T\ll F$.
The thermalization of ALPs and its cosmological
implications are discussed in Sec.~\ref{sec:thermalrelic}.

Near the electroweak crossover, the temperature dependence
of $C_H(T)$ is more involved.
We employ the continuum lattice results for the Higgs
condensate and its susceptibility in the dimensionally
reduced three-dimensional electroweak theory~\cite{DR}.
The thermal expectation value of the Higgs bilinear in
the four-dimensional theory is obtained using the
perturbative matching prescription of Ref.~\cite{LM}.
The temperature-independent matching contributions are
absorbed into the renormalized coefficients of the
vacuum ALP potential.

In the crossover region,
$140\,{\rm GeV}\lesssim T\lesssim170\,{\rm GeV}$,
the resulting Higgs bilinear can be approximated by a
smooth interpolation,
\begin{equation}
 C_H(T)\simeq
  D(T) c_{\rm br}(T)+\left( 1-D(T)\right) c_{\rm sym}(T),
 \label{eq:higgsapprox}
\end{equation}
where $c_{\rm br}(T)$ and $c_{\rm sym}(T)$ describe its
behavior on the broken and symmetric sides of the crossover,
respectively.
The interpolation function is taken to be
\begin{equation}
 D(T)=\frac{1}{1+\exp[(T-T_*)/\Delta T]},
\end{equation}
where $T_*$ and $\Delta T$ characterize the location
and width of the interpolation, respectively.
A smooth parametrization based on the lattice condensate
and its leading perturbative matching is given by
\begin{equation}
 \begin{aligned}
 c_{\rm br}(T)&=1-0.30x^2-0.499x^4,\\
 c_{\rm sym}(T)&=0.14+0.06y^2,
 \end{aligned}
\end{equation}
with $x=T/(160\,{\rm GeV})$,
$y=(T-170\,{\rm GeV})/(20\,{\rm GeV})$,
$T_*=159.9\,{\rm GeV}$, and
$\Delta T=0.75\,{\rm GeV}$.
The four coefficients are obtained by fitting to the
lattice-matched results with $T_*$ and $\Delta T$
held fixed.

Although the above parametrization is fitted in the
temperature range
$140\,{\rm GeV}\lesssim T\lesssim170\,{\rm GeV}$,
the surviving baryon asymmetry is determined predominantly
by the ALP motion at temperatures between
$130\,{\rm GeV}$ and $140\,{\rm GeV}$.
For the calculation of the baryon asymmetry, we therefore
extrapolate the broken-phase parametrization down to
$T\simeq130\,{\rm GeV}$.
Using alternative smooth continuations below the lattice
temperature range changes the required hierarchy $F/f$
by only a few percent for the benchmark considered below.

For the calculation of the induced oscillations,
we also consider profiles of $C_H(T)$ reconstructed
from the lattice data.
The profiles are matched to the high-temperature
approximation in Eq.~\eqref{eq:higgsrunning} well above
the electroweak crossover and to a smooth low-temperature
continuation satisfying $C_H(0)=1$.
The matching is performed over finite temperature
intervals, requiring continuity of $C_H(T)$ and its
first two temperature derivatives.

Since the two contributions to the ALP potential have
the same periodicity, its minimum and curvature can be
obtained analytically.
The position of the minimum is given by
\begin{equation}
 \theta_{\rm min}(T)
 =\arg\left[1+\epsilon C_H(T)e^{i\alpha}\right].
 \label{eq:minimum}
\end{equation}
At leading order in $M^2/(\lambda v^2)$,
we express the effective ALP mass as
\begin{equation}
 m_{\rm eff}(T)=r(T)m_\phi,
 \label{eq:mass}
\end{equation}
where $m_\phi$ is the ALP mass at zero temperature
to this order,
\begin{equation}
 m_\phi=
 \left(1+2\epsilon\cos\alpha+\epsilon^2\right)^{1/4}
 \frac{\Lambda^2}{F},
 \label{eq:vacmass}
\end{equation}
and
\begin{equation}
 r(T)\equiv
 \left(
 \frac{1+2\epsilon C_H(T)\cos\alpha+\epsilon^2 C_H^2(T)}
 {1+2\epsilon\cos\alpha+\epsilon^2}
 \right)^{1/4}.
 \label{eq:r}
\end{equation}
The vacuum normalization $C_H(0)=1$ ensures that $r(0)=1$.

\begin{figure*}[t]
\centering
\includegraphics[width=0.49\textwidth]{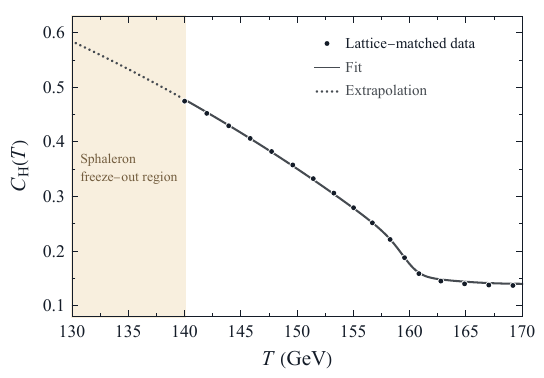}
\hfill
\includegraphics[width=0.49\textwidth]{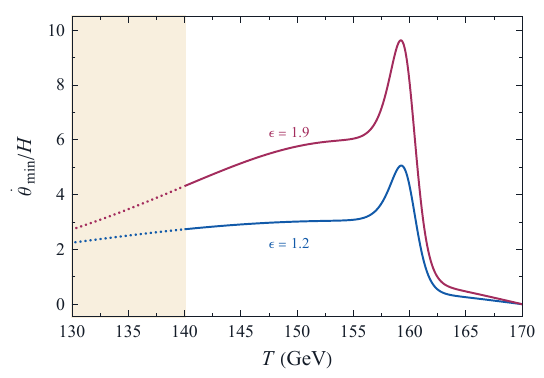}
\caption{
Left: Lattice-matched data for the normalized thermal
expectation value of the Higgs bilinear, $C_H(T)$,
together with the smooth parametrization.
Right: Angular velocity of the ALP potential minimum
in units of the Hubble rate for $\epsilon=1.2$ and
$1.9$ at $\alpha=2.4$, obtained from the same
parametrization without ALP backreaction.
The dotted curves correspond to the extrapolation
below $140\,{\rm GeV}$.
The shaded regions indicate the temperature interval
most relevant for the surviving baryon asymmetry.
}
\label{fig:higgs}
\end{figure*}

The left panel of Fig.~\ref{fig:higgs} shows the
lattice-matched values of $C_H(T)$ together with the
smooth parametrization and its extrapolation below
the lattice temperature range.
The right panel shows the corresponding angular velocity
of the ALP potential minimum in units of the Hubble rate,
obtained from the smooth parametrization for two values
of $\epsilon$.

At high temperatures satisfying $\epsilon C_H(T)\gg1$,
the Higgs-induced contribution dominates the ALP potential.
The minimum then approaches $\alpha$, and the effective
ALP mass is approximately given by
\begin{equation}
 m_{\rm eff}(T)\simeq
 \sqrt{\frac{\kappa_H(T)}{6}}\frac{M}{F}T.
 \label{eq:thermalmass}
\end{equation}
If oscillations begin in this regime, the onset occurs
earlier than in the absence of thermal Higgs fluctuations,
leading to a smaller primordial relic abundance.
 
\subsection{Early oscillations and primordial abundance}
\label{sec:onset}

We first examine the oscillations arising from a primordial
displacement of the ALP field.
Assuming radiation domination and neglecting dissipation
through interactions with the thermal plasma, the equation
of motion for the spatially homogeneous ALP field in the
potential of Eq.~\eqref{eq:potential} is given by
\begin{equation}
 \ddot\theta+3H\dot\theta
 +m_{\rm eff}^2\sin(\theta-\theta_{\rm min})=0,
 \label{eq:eom}
\end{equation}
where $m_{\rm eff}$ and $\theta_{\rm min}$ depend on
temperature as described above, and
$H\simeq1.66\sqrt{g_*}T^2/M_{\rm Pl}$ is the Hubble
expansion rate, with
$M_{\rm Pl}\simeq1.22\times10^{19}\,{\rm GeV}$.
Here, $g_*$ denotes the effective number of relativistic
degrees of freedom for the energy density.

We take the initial conditions at a temperature $T_i$
before the onset of coherent oscillations to be
$\theta(T_i)=\theta_{\rm min}(T_i)+\Delta\theta_i$
and $\dot\theta(T_i)=0$, where $\Delta\theta_i$
is the initial misalignment angle relative to the
potential minimum.
Both the Higgs-dependent and Higgs-independent
contributions to the ALP potential are assumed to
be present at $T_i$.

When the thermal Higgs contribution dominates the
ALP potential, $m_{\rm eff}$ is approximately proportional
to temperature, as given in Eq.~\eqref{eq:thermalmass}.
The ratio $m_{\rm eff}/H$ then increases as $T^{-1}$,
neglecting the mild temperature dependence of
$\kappa_H$ and $g_*$.
If oscillations begin in this regime, the oscillation
temperature $T_{\rm osc}$ defined by
$m_{\rm eff}(T_{\rm osc})=H(T_{\rm osc})$ is given by
\begin{equation}
 T_{\rm osc}\simeq
 \frac{\sqrt{\kappa_H\epsilon}}
 {(1+2\epsilon\cos\alpha+\epsilon^2)^{1/4}}
 \frac{m_\phi M_{\rm Pl}}{1.66\sqrt{3g_*}\,v},
 \label{eq:onset}
\end{equation}
where $g_*$ and $\kappa_H$ are evaluated at
$T_{\rm osc}$.
For fixed $\epsilon$ and $\alpha$, the oscillation
temperature is approximately proportional to $m_\phi$,
in contrast to the $m_\phi^{1/2}$ dependence for
a temperature-independent mass during radiation domination.

In terms of the displacement from the instantaneous
minimum, $q\equiv\theta-\theta_{\rm min}$,
Eq.~\eqref{eq:eom} reduces in the harmonic approximation to
\begin{equation}
 \ddot q+3H\dot q+m_{\rm eff}^2q
 =-\ddot\theta_{\rm min}-3H\dot\theta_{\rm min}.
 \label{eq:q}
\end{equation}
The homogeneous solution with initial conditions
$q_{\rm hom}(T_i)=\Delta\theta_i$ and
$\dot q_{\rm hom}(T_i)=0$ describes the primordial
oscillations, while the source term accounts for the
motion induced by the moving minimum.
At sufficiently high temperatures, the minimum is
nearly stationary at $\theta_{\rm min}\simeq\alpha$.
We first calculate the primordial abundance from the
homogeneous solution and examine the induced oscillations
separately in Sec.~\ref{sec:forced}.

Approximating $\kappa_H(T)$ by its value at $T_{\rm osc}$
and neglecting changes in the relativistic degrees of
freedom, the homogeneous equation can be solved in
terms of the dimensionless variable
$z\equiv m_{\rm eff}/H=T_{\rm osc}/T$.
In the limit $T_i\gg T_{\rm osc}$, the regular solution
is given by
\begin{equation}
 q_{\rm hom}=\Delta\theta_i\frac{\sin z}{z}.
 \label{eq:sinc}
\end{equation}
The primordial displacement remains nearly constant
for $z\ll1$ and oscillates for $z\gg1$ with an amplitude
$|\Delta\theta_i|/z$, giving an averaged energy density
$\rho_{\rm hom}\simeq F^2H^2\Delta\theta_i^2/2$.
This solution provides an analytical estimate of the
normalization of the primordial abundance without
treating the onset of oscillations as instantaneous.

To extend the solution beyond the thermal-mass regime,
we write $q_{\rm hom}=a^{-3/2}u$, where $a$ is the
scale factor.
During radiation domination, the homogeneous equation
then reduces to $\ddot u+\omega^2u=0$, with
$\omega^2=m_{\rm eff}^2+3H^2/4$.
Once $m_{\rm eff}\gg H$ and $|\dot\omega|\ll\omega^2$,
the evolution is well described by the WKB approximation.
Assuming entropy conservation and matching to the
large-$z$ limit of Eq.~\eqref{eq:sinc} for
$T_i\gg T_{\rm osc}$, we obtain 
\begin{equation}
 q_{\rm hom}\simeq
 \Delta\theta_i
 \sqrt{\frac{H(T_{\rm osc})s(T)}
 {\omega(t)s(T_{\rm osc})}}
 \sin\left(\int^t\omega(t')dt'+\delta\right),
 \label{eq:adiabaticsolution}
\end{equation}
where $s=(2\pi^2/45)g_{*s}T^3$ is the entropy density,
$g_{*s}$ is the effective number of relativistic degrees
of freedom for the entropy density, and $\delta$ is
a constant phase fixed by the matching.
This solution remains valid as the ALP mass approaches
its vacuum value, provided that the evolution is adiabatic.

In the oscillatory regime, $\omega\simeq m_{\rm eff}$
and the averaged energy density is given by
$\rho_{\rm hom}\simeq
F^2m_{\rm eff}^2q_{\rm hom,amp}^2/2$.
It follows from Eq.~\eqref{eq:adiabaticsolution}
that the oscillation action in a comoving volume,
$a^3\rho_{\rm hom}/m_{\rm eff}$,
is approximately conserved.
In the absence of entropy production, we have
\begin{align}
 \frac{\rho_{\rm hom}}{m_{\rm eff}s}
 &\simeq {\rm const.},
 \notag\\
 q_{\rm hom,amp}
 &\propto a^{-3/2}m_{\rm eff}^{-1/2},
 \label{eq:action}
\end{align}
where $q_{\rm hom,amp}$ denotes the oscillation
amplitude.
During the thermal-mass regime,
$m_{\rm eff}\propto\sqrt{\kappa_H(T)}\,a^{-1}$
for constant relativistic degrees of freedom.
The oscillation amplitude and energy density scale as
$\kappa_H^{-1/4}a^{-1}$ and $\kappa_H^{1/2}a^{-4}$,
respectively.
The nearly radiation-like scaling of the energy density
arises from the decrease in the ALP mass rather than
from a relativistic equation of state.
Once the mass approaches its vacuum value, the
energy density redshifts as $a^{-3}$.

The normalization in Eq.~\eqref{eq:adiabaticsolution}
fixes the conserved primordial ALP yield,
\begin{equation}
 Y_{\phi,\rm hom}\equiv
 \frac{\rho_{\rm hom}}{m_{\rm eff}s}
 \simeq
 \frac{H(T_{\rm osc})}
 {2s(T_{\rm osc})}F^2 \Delta\theta_i^2.
 \label{eq:homyield}
\end{equation}
For fixed relativistic degrees of freedom,
$H(T_{\rm osc})/s(T_{\rm osc})$ is inversely proportional
to $T_{\rm osc}$.
The thermal Higgs potential thus reduces the primordial
yield by increasing the oscillation temperature rather
than by dissipating the coherent oscillations.

For an ALP stable on cosmological time scales,
the present relic abundance from primordial oscillations
is given by
$\Omega_{\phi,\rm hom}h^2=m_\phi s_0Y_{\phi,\rm hom}/(\rho_c/h^2)$.
Using Eqs.~\eqref{eq:onset} and \eqref{eq:homyield},
we obtain
\begin{equation}
 \Omega_{\phi,\rm hom}h^2 =
 c_\phi
 \left(\frac{F}{10^{14}\,{\rm GeV}}\right)^2
 \Delta\theta_i^2,
 \label{eq:relic}
\end{equation}
with
\begin{equation}
 c_\phi\simeq
 24.7\frac{g_*}{g_{*s}}
 \frac{(1+2\epsilon\cos\alpha+\epsilon^2)^{1/4}}
 {\sqrt{\kappa_H\epsilon}}.
 \label{eq:cphi}
\end{equation}
Here, $g_*$, $g_{*s}$, and $\kappa_H$ are evaluated at
$T_{\rm osc}$.
We have used the present entropy density
$s_0\simeq2891\,{\rm cm}^{-3}$ and the critical density
$\rho_c/h^2\simeq1.054\times10^{-5}\,
{\rm GeV\,cm}^{-3}$.

For fixed $\epsilon$ and $\alpha$, the oscillation
temperature is approximately proportional to $m_\phi$.
At fixed $F$ and $\Delta\theta_i$, the primordial ALP
yield is approximately inversely proportional to
$m_\phi$, compensating for the explicit factor of
$m_\phi$ in the present energy density.
The primordial relic abundance is independent of
the ALP mass at leading order, with a weak mass
dependence arising from the temperature dependence
of $\kappa_H$ and the relativistic degrees of freedom.
In the limit $\epsilon\gg1$, the Higgs-induced contribution
to the ALP potential determines both the vacuum mass
and the effective mass at high temperatures, giving
$m_{\rm eff}/m_\phi\simeq\sqrt{\kappa_H(T)/3}\,T/v$.
At fixed $m_\phi$, the oscillation temperature then
becomes insensitive to $\epsilon$, and increasing
$\epsilon$ further does not lead to a parametrically
smaller primordial relic abundance.

\begin{figure*}[t]
\centering
\includegraphics[width=0.49\textwidth]{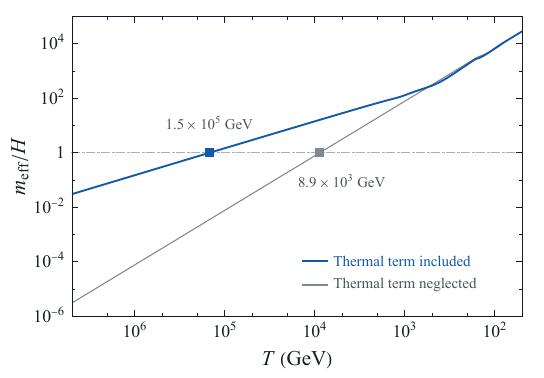}
\hfill
\includegraphics[width=0.49\textwidth]{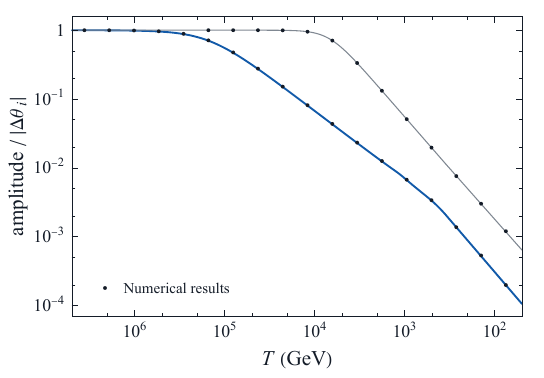}
\caption{Evolution of the primordial ALP oscillations
including and neglecting the thermal contribution to
the ALP potential for $(\epsilon,\alpha)=(1.2,2.4)$
and $m_\phi=0.1\,{\rm eV}$.
Left: Ratio of the effective ALP mass to the Hubble
rate, with the squares marking the onset of oscillations
defined by $m_{\rm eff}/H=1$.
Right: Primordial oscillation amplitude normalized to
the initial misalignment angle $|\Delta\theta_i|$.
The curves and dots represent the analytical and
numerical results, respectively.
Both cases have the same initial misalignment relative
to their respective potential minima and zero initial
angular velocity at $T_i=5\,{\rm PeV}$.
We take $g_*=g_{*s}=106.75$ and neglect ALP backreaction.}
\label{fig:evolution}
\end{figure*}

Compared with the free-field estimate with $\kappa_H=1$,
the Higgs thermal mass lowers the oscillation temperature
and increases the primordial ALP abundance.
For $(\epsilon,\alpha)=(1.2,2.4)$ and
$m_\phi=0.1\,{\rm eV}$, we obtain
$\kappa_H(T_{\rm osc})\simeq0.55$ using
Eq.~\eqref{eq:higgsrunning}.
The primordial abundance is about $35\%$ larger, and
the value of $F|\Delta\theta_i|$ required to produce
the observed dark matter abundance is reduced by
about $14\%$.

To quantify the suppression of the primordial abundance,
we compare with the case where thermal Higgs fluctuations
are neglected, keeping $F$ and the vacuum ALP potential
unchanged.
If oscillations begin well above the electroweak
crossover, the effective ALP mass is then constant
and given by $\Lambda^2/F$, and the oscillation
temperature is
\begin{equation}
 T_{\rm osc}^{(0)}\simeq
 \left(\frac{\Lambda^2 M_{\rm Pl}}
 {1.66\sqrt{g_*}F}\right)^{1/2}.
 \label{eq:onset0}
\end{equation}
Using the regular harmonic solution for a constant mass,
we obtain
\begin{equation}
 \frac{\Omega_{\phi,\rm hom}^{(0)}}
 {\Omega_{\phi,\rm hom}}
 \simeq
 2.1\frac{T_{\rm osc}}{T_{\rm osc}^{(0)}},
 \label{eq:suppression}
\end{equation}
for equal initial misalignment angles relative to
the respective potential minima, taking the relativistic
degrees of freedom to be the same at the two oscillation
temperatures.
The numerical factor $2.1\simeq8\Gamma^2(5/4)/\pi$
arises from the normalization of the constant-mass
solution in a radiation-dominated Universe.
For the representative choice
$(\epsilon,\alpha)=(1.2,2.4)$ considered below,
the suppression factor reads
\begin{equation}
 \frac{\Omega_{\phi,\rm hom}^{(0)}}
 {\Omega_{\phi,\rm hom}}
 \simeq 48\sqrt{\kappa_H(T_{\rm osc})}
 \left(\frac{m_\phi}{0.1\,{\rm eV}}\right)^{1/2}.
\end{equation}
For ALP masses of order $0.1\,{\rm eV}$, the primordial
abundance is reduced by a factor of several tens.
At fixed $F$, the initial misalignment angle required
to produce the observed dark matter abundance is
correspondingly several times larger.

Figure~\ref{fig:evolution} compares the evolution of
the primordial ALP oscillations in the two cases
where the thermal contribution to the ALP potential
is included or neglected.
For the parameters considered, the thermal contribution
raises the oscillation temperature from $8.9\,{\rm TeV}$
to about $150\,{\rm TeV}$.
Although the oscillation amplitude decreases more slowly
in the thermal-mass regime, the earlier onset leads to
a smaller amplitude by the electroweak epoch.
The numerical results agree well with the analytical
results derived above.

The above analytical results have been obtained in
the limit $T_i\gg T_{\rm osc}$.
In the harmonic approximation with a stationary minimum,
neglecting the temperature dependence of $\kappa_H$
and the relativistic degrees of freedom, the initial
condition $\dot\theta(T_i)=0$ at a finite temperature
$T_i$ gives
\begin{equation}
 \frac{\Omega_{\phi,\rm hom}(T_i)}
 {\Omega_{\phi,\rm hom}(T_i\to\infty)}
 \simeq
 1+\left(\frac{T_{\rm osc}}{T_i}\right)^2,
 \label{eq:finitefactor}
\end{equation}
corresponding to a correction of about $4\%$ for
$T_i=5T_{\rm osc}$.
At fixed $T_i$, the correction increases with the ALP
mass because $T_{\rm osc}$ is approximately proportional
to $m_\phi$.
This introduces an additional mass dependence into
the primordial relic abundance.

In deriving the primordial relic abundance, we have
assumed adiabatic evolution once the oscillations
are established.
We next examine how oscillations induced by the motion
of the potential minimum during the electroweak crossover
affect the total coherent ALP abundance.

\subsection{Crossover-induced oscillations}
\label{sec:forced}

In contrast to the scenario of Ref.~\cite{ImJeongLee},
where additional dissipation suppresses the primordial
ALP oscillations, the primordial oscillations in our
scenario can survive through the electroweak crossover.
In the approximate Higgs profile adopted in
Ref.~\cite{ImJeongLee}, the first temperature derivative
of the squared Higgs background is discontinuous at the
crossover temperature, leading to an abrupt change in
$\dot\theta_{\rm min}$.
Although the ALP field and its velocity remain continuous,
the velocity relative to the potential minimum,
$\dot q=\dot\theta-\dot\theta_{\rm min}$, changes
discontinuously.
From Eq.~\eqref{eq:q}, the oscillation excited by
this discontinuity has an amplitude of order
\begin{equation}
 q_{\rm kick}\simeq
 \frac{|\Delta\dot\theta_{\rm min}|}{m_{\rm eff}},
 \label{eq:artificialkick}
\end{equation}
where $\Delta\dot\theta_{\rm min}$ denotes the discontinuity
in the velocity of the potential minimum and $m_{\rm eff}$
is evaluated at the crossover temperature.
Such an excitation is an artifact of the approximation
to the Higgs background.

\begin{figure*}[t]
\centering
\includegraphics[width=0.49\textwidth]{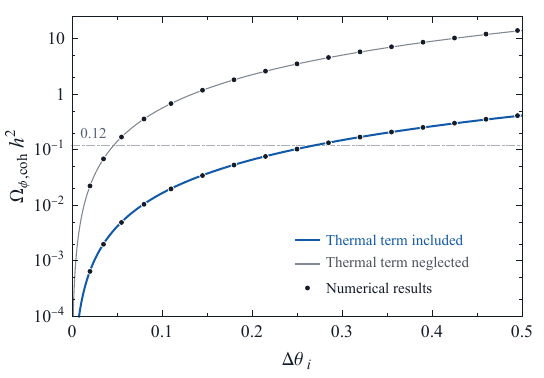}
\hfill
\includegraphics[width=0.49\textwidth]{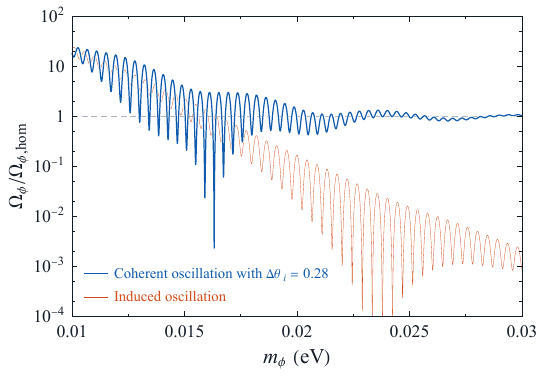}
\caption{Relic abundance of the Higgs-coupled ALP for
$(\epsilon,\alpha)=(1.2,2.4)$ and
$F=2.4\times10^{13}\,{\rm GeV}$.
Left: Coherent abundance $\Omega_{\phi,\rm coh}h^2$
as a function of the initial misalignment angle
$\Delta\theta_i$ at $m_\phi=0.1\,{\rm eV}$,
including and neglecting the thermal contribution
to the ALP potential.
The dots and curves represent the numerical results
and analytical predictions for the primordial
abundance, respectively.
Right: Mass dependence of the total coherent abundance
for $\Delta\theta_i=0.28$ and the abundance of the
induced oscillations alone, both normalized to the
analytical primordial abundance for the same
misalignment and $T_i=5T_{\rm osc}$, including the
finite initial temperature correction.
ALP backreaction on the Higgs sector is included only
in the right panel.}
\label{fig:relic}
\end{figure*}

For illustration, we adopt a simple Higgs profile
with the free-field thermal contribution $T^2/(3v^2)$
and approximate the condensate contribution to $C_H$
by $1-T^2/T_c^2$ below $T_c=153\,{\rm GeV}$
and zero above it.
The Higgs bilinear is continuous at $T_c$, but its
first temperature derivative is not.
For $(\epsilon,\alpha)=(1.2,2.4)$ and
$m_\phi=0.1\,{\rm eV}$, Eq.~\eqref{eq:artificialkick}
gives an oscillation amplitude of about $6\times10^{-4}$,
neglecting ALP backreaction.
For $F=2.4\times10^{13}\,{\rm GeV}$, this is about four
times the amplitude of the primordial oscillations
at the crossover if they account for the observed
dark matter abundance.
The abundance from this artificial excitation alone
would exceed the primordial abundance by more than
an order of magnitude.

An instantaneous kick of this kind is absent for a smooth
electroweak crossover, although the motion of the minimum
can still induce oscillations.
The excitation is suppressed in the adiabatic limit,
$m_{\rm eff}\Delta t_{\rm EW}\gg1$, where
$\Delta t_{\rm EW}$ characterizes the time scale over which
the potential minimum changes during the crossover.
The action of the primordial oscillations is approximately
conserved as long as the effective mass varies adiabatically.
For lighter ALPs, however, the longer oscillation period
makes the induced oscillations potentially important
for the total relic abundance.

Even if $\dot\theta_{\rm min}$ is continuous,
a discontinuity in $\ddot\theta_{\rm min}$ leads
to a sudden change in the source term in
Eq.~\eqref{eq:q}, exciting oscillations with
an amplitude of order
$|\Delta\ddot\theta_{\rm min}|/m_{\rm eff}^2$.
Since the amplitude of the primordial oscillations
has already been reduced by cosmological expansion,
even a small excitation of this kind can affect
the relic abundance.

More generally, the induced oscillations depend on
variations of $C_H(T)$ on the ALP oscillation time scale.
Neglecting the temperature dependence of $g_{*s}$,
the temperature changes by approximately
$2\pi HT/m_{\rm eff}$ during one oscillation period,
which is less than $1\,{\rm GeV}$ near the crossover
for representative ALP masses around $0.1\,{\rm eV}$.
Higgs profiles with nearly identical values of $C_H(T)$
can therefore give quite different amplitudes
for the induced oscillations.
Away from a cancellation of the two potential terms,
continuity of $C_H(T)$ and its first two temperature
derivatives ensures continuity of the velocity and
acceleration of the potential minimum.
A reliable determination of the induced oscillation
amplitude also requires numerical stability against
variations in the interpolation procedure and
matching intervals.

To examine the effect of the induced oscillations
on the relic abundance, we numerically solve
Eq.~\eqref{eq:eom} with the temperature-dependent ALP
potential in the absence of ALP backreaction on
the Higgs sector.
When the backreaction is included, we solve
Eq.~\eqref{eq:q} in the harmonic approximation
using the potential minimum and effective mass
derived in Sec.~\ref{sec:consistency}.
Once the motion of the minimum becomes negligible
and the oscillations evolve adiabatically in the
harmonic regime, the yield of the coherent oscillations
is evaluated as
\begin{equation}
 Y_{\phi,\rm coh}=
 \frac{1}{m_{\rm eff}s}
 \left\langle
 \frac{F^2}{2}\dot q^2+V_\phi-V_{\rm min}
 \right\rangle,
 \label{eq:numyield}
\end{equation}
where $V_{\rm min}$ is the value of the potential
at its instantaneous minimum and the brackets denote
an average over an oscillation period.
In the harmonic approximation with backreaction,
the potential energy is evaluated as
$V_\phi-V_{\rm min}\simeq F^2m_{\rm eff}^2q^2/2$.
The analytical primordial abundance used for comparison
in the thermal-mass case includes the finite initial
temperature correction in Eq.~\eqref{eq:finitefactor}.

The oscillations sourced by the motion of the potential
minimum can be studied separately by setting
$\Delta\theta_i=0$, with the same initial temperature
and $\dot\theta(T_i)=0$.
This corresponds to $q(T_i)=0$ and
$\dot q(T_i)=-\dot\theta_{\rm min}(T_i)$ in
Eq.~\eqref{eq:q}.
We denote the resulting abundance by
$\Omega_{\phi,\rm forc}$.
In the harmonic approximation, the primordial and
induced oscillations correspond to the homogeneous
and sourced solutions of Eq.~\eqref{eq:q}, respectively.
Their late-time amplitudes are proportional to the
square roots of the respective relic abundances.
Their coherent superposition implies
\begin{equation}
 \left|
 \sqrt{\Omega_{\phi,\rm coh}}
 -\sqrt{\Omega_{\phi,\rm hom}}
 \right|
 \leq\sqrt{\Omega_{\phi,\rm forc}},
 \label{eq:interference}
\end{equation}
where $\Omega_{\phi,\rm coh}$ denotes the total coherent
abundance.
Even for $\Omega_{\phi,\rm forc}/\Omega_{\phi,\rm hom}=10^{-2}$,
the total abundance can thus differ from the primordial
abundance by up to $21\%$ due to the coherent superposition.
In the harmonic regime, reversing the sign of
$\Delta\theta_i$ reverses the sign of the homogeneous
solution without affecting the induced oscillations,
and hence changes the sign of the interference term.

Figure~\ref{fig:relic} compares the numerical relic
abundance with the analytical prediction for the
primordial abundance.
The left panel shows the effect of the thermal
contribution to the ALP potential for different
initial misalignment angles.
We show only positive values of $\Delta\theta_i$,
since the sign dependence of the relic abundance is
negligible near the observed dark matter abundance
for the ALP mass considered.
To examine the mass range in which the primordial
oscillations dominate, we show in the right panel
the total coherent abundance for $\Delta\theta_i=0.28$
and the abundance of the induced oscillations alone.
Both are normalized to the analytical primordial
abundance for the same misalignment.
The rapid variations of the total coherent abundance
with the ALP mass reflect the interference between
the primordial and induced oscillations, as described
by Eq.~\eqref{eq:interference}.
The total coherent abundance approaches the primordial
abundance as the ALP mass increases.

For $(\epsilon,\alpha)=(1.2,2.4)$,
$F=2.4\times10^{13}\,{\rm GeV}$, and
$m_\phi=0.1\,{\rm eV}$, we examine the induced oscillations
including the ALP backreaction on the Higgs sector.
For $|\Delta\theta_i|=0.28$ and $T_i=5T_{\rm osc}$,
we obtain
\begin{equation}
 \frac{\Omega_{\phi,\rm forc}}{\Omega_{\phi,\rm hom}}
 \lesssim10^{-5}.
\end{equation}
Even for maximal interference, the total coherent
abundance differs from the primordial abundance by
less than $1\%$ at this benchmark point.
The amplitude of the induced oscillations depends on
the detailed temperature evolution of the Higgs bilinear.
For the parameters in the right panel of Fig.~\ref{fig:relic},
the induced abundance is less than $1\%$ of the primordial
abundance at $m_\phi\simeq0.03\,{\rm eV}$.
For sufficiently light ALPs, however, the induced
abundance alone can exceed the observed dark matter
abundance.

In the regime where the primordial oscillations
dominate the ALP relic abundance, we now examine
whether the slow motion of the ALP following the
potential minimum near sphaleron freeze-out can
generate the observed baryon asymmetry.

\section{ALP Cogenesis}\label{sec:cogenesis}

\subsection{Spontaneous electroweak baryogenesis}

The ALP interaction responsible for spontaneous
electroweak baryogenesis is taken to be
\begin{equation}
 \mathcal L =
 -\frac{\phi}{32\pi^2 f}
 \left(
 g^2W^a_{\mu\nu}\widetilde W^{a\mu\nu}
 +c_Yg'^2B_{\mu\nu}\widetilde B^{\mu\nu}
 \right),
 \label{eq:anom}
\end{equation}
where $g$ and $g'$ are the $SU(2)_L$ and $U(1)_Y$
gauge couplings, respectively, and $c_Y$ parametrizes
the relative strength of the hypercharge anomaly.
The scale $f$ of the anomalous coupling is in general
different from the ALP decay constant $F$.
A large hierarchy between these scales can arise,
for instance, through the clockwork mechanism
\cite{ChoiImClockwork,KaplanRattazzi}.

After electroweak symmetry breaking, the tree-level
ALP--photon coupling is proportional to $1+c_Y$.
It thus vanishes for $c_Y=-1$, while the coupling to
the weak gauge fields remains nonzero~\cite{CraigHookKasko}.
We focus on this photophobic case to avoid stringent
stellar cooling constraints on the photon coupling.
The remaining constraints from radiatively induced ALP
couplings are discussed in Sec.~\ref{sec:photophobia}.
We also assume that the ALP has no anomalous coupling
to gluons, since such a coupling with a suppression
scale comparable to $f$ would induce an ALP mass
through QCD dynamics well above the sub-eV range
of interest.

For $c_Y=-1$, the anomaly relation for the baryon
current $j_B^\mu$ allows Eq.~\eqref{eq:anom} to be
written, up to a total derivative, as
\begin{equation}
 \mathcal L =
 \frac{1}{N_g f}(\partial_\mu\phi)j_B^\mu,
 \label{eq:baryoncurrent}
\end{equation}
where $N_g=3$ is the number of fermion generations.
For a spatially homogeneous ALP field,
$\dot\phi/(N_g f)$ acts as an effective chemical potential
for baryon number, favoring a nonzero equilibrium baryon
density in the presence of rapid sphaleron transitions.

A sphaleron transition changes both baryon and lepton
numbers by $N_g$.
The ALP velocity introduces a free-energy bias
$\dot\phi/f$ between neighboring electroweak
topological sectors, while the fermion chemical
potentials give rise to washout of the baryon asymmetry.
For $B-L=0$, vanishing net hypercharge, and chemical
equilibrium among the SM particles apart from
sphaleron transitions, the fermionic contribution
to the free-energy bias is given by
$79n_B/(12T^2)$ in the relativistic limit.
We use the leading-order relativistic susceptibilities
throughout the temperature interval relevant to
baryogenesis, neglecting corrections due to
electroweak symmetry breaking and higher-order
corrections from SM interactions
\cite{BurnierLaineShaposhnikov,BensoEtAl}.
Neglecting the contribution from hypermagnetic helicity
and assuming entropy conservation, the baryon yield
$Y_B\equiv n_B/s$ evolves according to
\cite{ImJeongLee,Moore1996}
\begin{equation}
 \dot Y_B=\Gamma_B
 \left(
 \frac{12T^2}{79s}\frac{F}{f}\dot\theta-Y_B
 \right),
 \label{eq:transport}
\end{equation}
where
\begin{equation}
 \Gamma_B=\frac{79N_g}{24}
 \frac{\Gamma_{\rm sph}(T)}{T^3}
 \label{eq:baryonrelaxation}
\end{equation}
is the baryon number relaxation rate, and
$\Gamma_{\rm sph}$ is the sphaleron diffusion
rate per unit volume.
The two terms in parentheses in Eq.~\eqref{eq:transport}
describe baryon production driven by the ALP motion
and washout, respectively.

We employ the lattice results of Ref.~\cite{DRT}
for the SM sphaleron rate.
In the electroweak-symmetric phase,
$\Gamma_{\rm sph}/T^4\simeq(18\pm3)\alpha_W^5$,
where $\alpha_W=g^2/(4\pi)$.
On the broken side of the crossover, the rate
decreases rapidly with decreasing temperature
and is well approximated by
\begin{equation}
 \ln\left(\frac{\Gamma_{\rm sph}}{T^4}\right)
 =(0.83\pm0.01)\frac{T}{\mathrm{GeV}}
 -(147.7\pm1.9),
 \label{eq:lattice}
\end{equation}
for $130\,{\rm GeV}<T<T_{\rm EW}$,
with $T_{\rm EW}=(159.5\pm1.5)\,{\rm GeV}$
denoting the electroweak crossover temperature.
We use the central values in our numerical analysis.

For an initial time $t_i$ well before sphaleron
freeze-out, the contribution of the initial baryon
asymmetry to the final yield is negligible due to
efficient sphaleron transitions.
The solution of Eq.~\eqref{eq:transport} then gives
\begin{equation}
 Y_B(\infty)=
 \frac{F}{f}\int_{t_i}^{\infty}dt\,
 K(t)\frac{12T^2}{79s}\dot\theta,
 \label{eq:kernel}
\end{equation}
where
\begin{equation}
 K(t)=\Gamma_B(t)
 \exp\left[-\int_t^\infty dt'\,\Gamma_B(t')\right]
 \label{eq:weight}
\end{equation}
is the weight function accounting for baryon
production at time $t$ and subsequent washout.
The integral of $K(t)$ over time is approximately
unity when the integrated washout is large.

For the central values of the lattice sphaleron
rate and $g_*=g_{*s}=106.75$, the weight function
in the temperature variable, $K(t)/(HT)$,
peaks at $T\simeq137\,{\rm GeV}$, above the
conventional sphaleron freeze-out temperature
$T_{\rm sph}=131.7\pm2.3\,{\rm GeV}$
\cite{DRT}.
The surviving baryon asymmetry is thus particularly
sensitive to the ALP motion shortly before sphaleron
freeze-out.
We next examine how the motion of the potential
minimum depends on the relative strength and phase
of the two contributions to the ALP potential.

\subsection{Baryogenesis from the moving minimum}

As shown in Sec.~\ref{sec:dm}, primordial ALP
oscillations can account for the observed dark matter
abundance.
Since the baryon source is linear in the ALP velocity,
the contribution of rapid oscillations to the final
baryon asymmetry tends to average out.
The contribution of the displacement
$q=\theta-\theta_{\rm min}$ to Eq.~\eqref{eq:kernel}
involves the integral of $\dot q$ weighted by
$T^2K(t)/s$.
Integrating by parts and neglecting the boundary terms,
one finds that the contribution from rapid oscillations
is suppressed when the oscillation period is short
compared with the time scale over which the weight
varies.
When the ALP follows the motion of the minimum apart
from rapid oscillations, the surviving baryon asymmetry
is therefore determined mainly by the motion of the
minimum.

The angular velocity of the potential minimum is obtained
from Eq.~\eqref{eq:minimum},
\begin{equation}
 \dot\theta_{\rm min}=
 \frac{\epsilon\sin\alpha}
 {1+2\epsilon C_H\cos\alpha+\epsilon^2 C_H^2}
 \dot C_H.
 \label{eq:minvelocity}
\end{equation}
For $\epsilon C_H\ll1$, the minimum lies close
to $\theta=0$, while for $\epsilon C_H\gg1$,
it lies close to $\theta=\alpha$.
In either limit, the motion of the minimum is suppressed.
For a fixed nontrivial relative phase, the magnitude of
$d\theta_{\rm min}/d\ln C_H$ is maximal at
$\epsilon C_H=1$.
Baryon production is therefore enhanced when the two
contributions to the ALP potential are comparable
in size near sphaleron freeze-out.

The Higgs profile in Eq.~\eqref{eq:higgsapprox} gives
$C_H\simeq0.51$ at $T\simeq137\,{\rm GeV}$,
where the weight function peaks.
At this temperature, $\dot\theta_{\rm min}/H\simeq2.6$
and $3.8$ for $\epsilon=1.2$ and $1.9$, respectively,
at $\alpha=2.4$, as shown in the right panel of
Fig.~\ref{fig:higgs}.
Approximating $C_H$ in the denominator of
Eq.~\eqref{eq:minvelocity} by its value at this
temperature while retaining the temperature dependence
of $\dot C_H$, we obtain from Eq.~\eqref{eq:kernel}
\begin{equation}
 Y_B(\infty)\simeq
 9.3\times10^{-19}
 \frac{\epsilon\sin\alpha}
 {1+1.02\epsilon\cos\alpha+0.26\epsilon^2}
 \frac{F}{f}.
 \label{eq:BAUapprox}
\end{equation}
The observed baryon asymmetry,
$Y_B^{\rm obs}\simeq8.6\times10^{-11}$, then requires
\begin{equation}
 \left(\frac{F}{f}\right)_{\rm BAU}
 \simeq 9.2\times10^7
 \frac{1+1.02\epsilon\cos\alpha+0.26\epsilon^2}
 {\epsilon\sin\alpha},
 \label{eq:BGapprox}
\end{equation}
where $(F/f)_{\rm BAU}$ denotes the value of $F/f$
required for successful baryogenesis.
We take $0<\alpha<\pi$ to obtain a positive
baryon asymmetry in our convention.
The approximation becomes less accurate when the
two potential terms nearly cancel, in which case
the ALP may not follow the potential minimum
adiabatically.

For a fixed relative phase, the required hierarchy
$(F/f)_{\rm BAU}$ is minimized at $\epsilon\simeq2$,
as follows from Eq.~\eqref{eq:BGapprox}.
It increases as $\epsilon^{-1}$ for small $\epsilon$
and as $\epsilon$ for large $\epsilon$.
At the minimum, Eq.~\eqref{eq:BGapprox} gives
$(F/f)_{\rm BAU}\simeq9.4\times10^7\cot(\alpha/2)$.
A small relative phase thus requires a large hierarchy
because the two potential terms favor nearly the
same field value.

\begin{figure*}[t]
\centering
\includegraphics[width=0.49\textwidth]{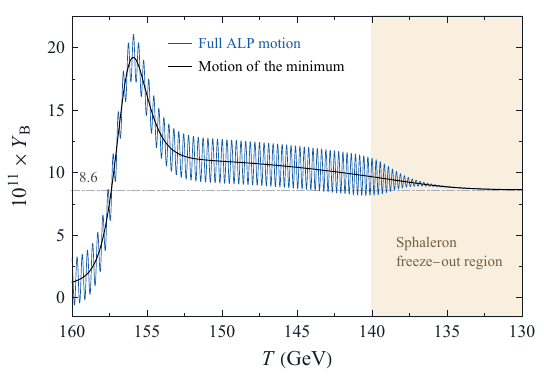}
\hfill
\includegraphics[width=0.49\textwidth]{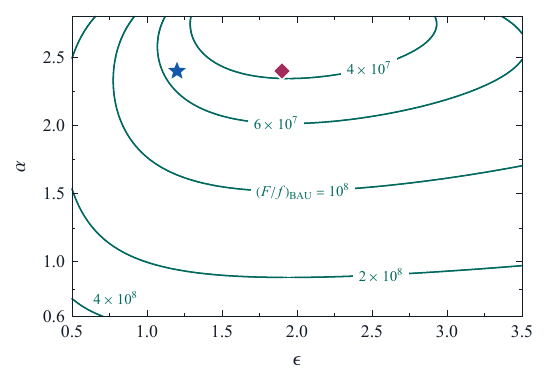}
\caption{Baryogenesis from the Higgs-coupled ALP.
Left: Evolution of the baryon yield $Y_B(T)$ obtained
from the full ALP trajectory with $\Delta\theta_i=0.28$
and from the motion of the potential minimum alone for
$(\epsilon,\alpha)=(1.2,2.4)$,
$m_\phi=0.1\,{\rm eV}$,
$F=2.4\times10^{13}\,{\rm GeV}$,
and $f=4.6\times10^5\,{\rm GeV}$.
The horizontal line indicates the observed baryon
yield, and the shaded region indicates the temperature
interval relevant to sphaleron freeze-out.
Right: Hierarchy $(F/f)_{\rm BAU}$ required to account
for the observed baryon asymmetry as a function of
$\epsilon$ and $\alpha$.
The star and diamond correspond to
$(\epsilon,\alpha)=(1.2,2.4)$ and $(1.9,2.4)$,
respectively.
The ALP backreaction on the Higgs sector is included
only in the left panel.}
\label{fig:cogenesis}
\end{figure*}

Numerical evaluation of Eq.~\eqref{eq:kernel}
with $\dot\theta=\dot\theta_{\rm min}$ using the
Higgs profile in Eq.~\eqref{eq:higgsapprox} gives
\begin{equation}
 \left(\frac{F}{f}\right)_{\rm BAU}
 \simeq5.4\times10^7
 \label{eq:BGbenchmark}
\end{equation}
for $(\epsilon,\alpha)=(1.2,2.4)$,
in good agreement with Eq.~\eqref{eq:BGapprox}.
The ALP backreaction on the Higgs sector has been
neglected here and will be examined in
Sec.~\ref{sec:consistency}.

For the same values of $\epsilon$ and $\alpha$,
the left panel of Fig.~\ref{fig:cogenesis} compares
the evolution of the baryon yield obtained from the
full ALP trajectory with that obtained from the
motion of the potential minimum alone, including
the ALP backreaction on the Higgs sector.
The rapid ALP oscillations lead to sizable variations
in the baryon yield before sphaleron freeze-out,
but their contribution to the final baryon asymmetry
is negligible.
The right panel shows the dependence of
$(F/f)_{\rm BAU}$ on the relative strength and phase
of the two contributions to the ALP potential,
neglecting the backreaction.

\subsection{Cogenesis conditions}

When primordial ALP oscillations account for the
observed dark matter abundance and the motion of the
potential minimum determines the baryon asymmetry,
the two abundance conditions fix $F|\Delta\theta_i|$
and $F/f$, respectively, at leading order for given
relative potential parameters.
Using $\Omega_{\rm cdm}h^2\simeq0.12$
\cite{Planck2018}, we obtain from Eq.~\eqref{eq:relic}
\begin{equation}
 f|\Delta\theta_i|\simeq
 6.3\times10^4\,{\rm GeV}
 \left(\frac{10^8}{(F/f)_{\rm BAU}}\right)
 \left(\frac{30}{c_\phi}\right)^{1/2}.
 \label{eq:cog}
\end{equation}
Here, $c_\phi$ is given by Eq.~\eqref{eq:cphi}
and is around $30$ for representative ALP parameters.
For a finite initial temperature $T_i$ with
$\dot\theta(T_i)=0$, the right-hand side of
Eq.~\eqref{eq:cog} is multiplied by the correction
factor $(1+(T_{\rm osc}/T_i)^2)^{-1/2}$
from Eq.~\eqref{eq:finitefactor}.

Equation~\eqref{eq:cog} shows how the initial
misalignment required for ALP cogenesis depends
on the relative strength of the two potential terms.
For a fixed relative phase, the product
$f|\Delta\theta_i|$ scales approximately as $\epsilon^{5/4}$
for small $\epsilon$, provided that the thermal
contribution dominates at the onset of oscillations.
In the large-$\epsilon$ limit, $c_\phi$ becomes
independent of $\epsilon$, whereas the baryon
yield at fixed $F/f$ decreases as $\epsilon^{-1}$,
giving $f|\Delta\theta_i|\propto\epsilon^{-1}$.
At fixed $f$, the initial misalignment angle
required for ALP cogenesis is small in either limit.
ALP cogenesis with sizable initial misalignment
angles favors values of $\epsilon$ of order unity.

For $(\epsilon,\alpha)=(1.2,2.4)$ and
$m_\phi=0.1\,{\rm eV}$, Eqs.~\eqref{eq:BGbenchmark}
and \eqref{eq:cog} give
\begin{equation}
 f|\Delta\theta_i|\simeq1.2\times10^5\,{\rm GeV},
 \label{eq:cogbenchmark}
\end{equation}
where we have taken $g_*=g_{*s}$ and
$T_i\gg T_{\rm osc}$, neglecting the ALP
backreaction on the Higgs sector.
For $f=5\times10^5\,{\rm GeV}$, both observed
abundances can be obtained with
$|\Delta\theta_i|\simeq0.24$.
At fixed relative potential parameters, a lower
bound on $f$ from stellar cooling translates
into an upper bound on the initial misalignment
angle compatible with ALP cogenesis.

At leading order, the two abundance conditions do
not select a particular ALP mass.
For sufficiently light ALPs, however, oscillations
induced during the electroweak crossover can
overproduce dark matter even in the absence of an
initial misalignment.
We focus on the mass range in which primordial
oscillations dominate the relic abundance, without
relying on destructive interference with the induced
oscillations.
The requirement of a SM-like electroweak crossover
and phenomenological constraints further restrict
the ALP mass range.
We examine these conditions in the next section,
taking into account the ALP backreaction on the
Higgs sector.


\section{Constraints and Cosmological Implications}
\label{sec:implications}

\subsection{Astrophysical and experimental constraints}
\label{sec:photophobia}

After electroweak symmetry breaking,
Eq.~\eqref{eq:anom} gives the tree-level ALP--photon
interaction
\begin{equation}
 \mathcal L =
 -\frac{\alpha_{\rm em}(1+c_Y)}{8\pi f}
 \phi F_{\mu\nu}\widetilde F^{\mu\nu},
 \label{eq:photon}
\end{equation}
where $\alpha_{\rm em}$ is the electromagnetic fine
structure constant and $F_{\mu\nu}$ is the electromagnetic
field strength.
The globular cluster bound \cite{DolanHiskensVolkas}
requires
\begin{equation}
 \frac{|1+c_Y|}{f}
 \lesssim4.0\times10^{-8}\,{\rm GeV}^{-1}.
 \label{eq:photonbound}
\end{equation}
For $|1+c_Y|\sim1$, this implies
$f\gtrsim2.5\times10^7\,{\rm GeV}$.
Equation~\eqref{eq:cog} would then require
$|\Delta\theta_i|\lesssim10^{-2}$
for the representative potential parameters
considered above.
This tree-level photon coupling vanishes in the
photophobic case, $c_Y=-1$, while the coupling to
the weak gauge fields remains nonzero
\cite{CraigHookKasko}.

Even in the photophobic case, electroweak radiative
corrections to the anomalous ALP interactions
generate couplings to photons and SM fermions.
The induced on-shell photon coupling in vacuum
vanishes as $m_\phi^2$ in the limit $m_\phi\to0$,
whereas the coefficients of the derivative couplings
to fermions are not suppressed by the ALP mass
\cite{CraigHookKasko,BauerLowEnergy}.
The fermion couplings thus provide important
astrophysical constraints on light photophobic ALPs.

We denote by $\Lambda_{\rm anom}$ the UV matching
scale at which the photophobic boundary condition
is imposed.
We assume no tree-level derivative ALP couplings
to SM fermions and retain the leading logarithmic
contributions generated below this scale.
Radiative corrections then induce the interactions
\begin{equation}
 \mathcal L =
 \sum_\psi\frac{c_\psi}{2f}
 (\partial_\mu\phi)\bar\psi\gamma^\mu\gamma^5\psi,
 \label{eq:fermion}
\end{equation}
where the coefficients $c_\psi$ for charged SM fermions
at the electroweak scale are given at leading
logarithmic order by \cite{CraigHookKasko}
\begin{equation}
 c_\psi\simeq
 \frac{3\alpha_{\rm em}^2}{8\pi^2}
 \left(
 \frac{3}{4s_W^4}
 -\frac{Y_{\psi_L}^2+Y_{\psi_R}^2}{c_W^4}
 \right)
 \ln\left(\frac{\Lambda_{\rm anom}}{m_W}\right).
 \label{eq:fermioncoeff}
\end{equation}
Here, $s_W$ and $c_W$ are the sine and cosine of the
weak mixing angle, respectively, and $Y_{\psi_L}$
and $Y_{\psi_R}$ are the hypercharges of the
left- and right-handed fermions in the convention
$Q=T_3+Y$.

The production of ALPs through the electron coupling
provides an additional energy-loss channel in red
giants, increasing the luminosity at the tip of the
red-giant branch.
The observed luminosity constrains the ALP--electron
coupling to $|c_e|m_e/f\lesssim1.5\times10^{-13}$
\cite{CapozziRaffelt,Straniero}.
Equation~\eqref{eq:fermioncoeff} then gives
\begin{equation}
 f\gtrsim10^5\,{\rm GeV}\,
 \ln\left(\frac{\Lambda_{\rm anom}}{m_W}\right).
 \label{eq:electron}
\end{equation}
This yields $f\gtrsim2.5\times10^5\,{\rm GeV}$ and
$5\times10^5\,{\rm GeV}$ for
$\Lambda_{\rm anom}=1\,{\rm TeV}$ and $10\,{\rm TeV}$,
respectively, and $f\gtrsim9\times10^5\,{\rm GeV}$
for $\Lambda_{\rm anom}=500\,{\rm TeV}$.
These estimates depend on the UV boundary conditions
and receive corrections from the running of the SM
couplings and finite electroweak matching
\cite{BauerLowEnergy}.
For these matching scales, the red-giant cooling
bound can be satisfied with $f<10^6\,{\rm GeV}$.
The validity of the ALP evolution at temperatures
above $\Lambda_{\rm anom}$ is discussed in
Sec.~\ref{sec:consistency}.

The radiatively induced quark couplings give rise
to ALP couplings to nucleons, which are constrained
by supernova cooling.
Matching the quark axial currents onto the nucleon
currents, we obtain from the SN~1987A energy-loss
constraint
\begin{equation}
 f\gtrsim2\times10^4\,{\rm GeV}\,
 \ln\left(\frac{\Lambda_{\rm anom}}{m_W}\right),
 \label{eq:supernova}
\end{equation}
assuming free-streaming ALPs produced through
nucleon bremsstrahlung \cite{CarenzaBrems,PDGAxion}.
This bound is weaker than the red-giant bound
in Eq.~\eqref{eq:electron}.
Production processes involving thermal pions can
strengthen the supernova bound \cite{CarenzaPions},
depending on the ALP couplings to hadrons and the
properties of dense nuclear matter.
Given these uncertainties, we use the red-giant
cooling bound as the reference astrophysical
constraint on $f$.

The ALP--Higgs interaction provides another set of
constraints through the mixing between the ALP
and the Higgs boson.
The off-diagonal element of the vacuum mass matrix
obtained from Eq.~\eqref{eq:tree} is given by
$M^2v\sin(\theta_{\rm min}(0)-\alpha)/F$.
Using the vacuum ALP minimum and mass, we obtain
\begin{equation}
 \theta_{\rm mix}\simeq
 \frac{2m_\phi^2F}{vm_h^2}
 \frac{\epsilon\sin\alpha}
 {1+2\epsilon\cos\alpha+\epsilon^2},
 \label{eq:mix}
\end{equation}
for $m_\phi\ll m_h$, 
where $m_h\simeq125\,{\rm GeV}$ is the Higgs boson
mass and $\theta_{\rm mix}$ denotes the Higgs
admixture in the light mass eigenstate.
The mixing induces scalar Yukawa couplings of
the ALP to SM fermions, independently of its
anomalous interactions.

Through its scalar coupling to nucleons, the ALP
mediates an attractive Yukawa force between
macroscopic bodies.
The interaction potential between two point masses
$m_A$ and $m_B$ separated by a distance $R$ reads
\begin{equation}
 U(R)=-\frac{G_Nm_Am_B}{R}
 \left(1+\alpha_5e^{-R/\lambda_\phi}\right),
\end{equation}
where $G_N$ is Newton's constant, and $\alpha_5$ and
$\lambda_\phi$ characterize the strength relative to
gravity and the range of the Yukawa interaction,
respectively.
Neglecting the small dependence on the nuclear
composition of the bodies, we obtain
\begin{align}
 \alpha_5&\simeq
 \frac{M_{\rm Pl}^2}{4\pi}
 \left(\frac{g_{hNN}}{m_N}\right)^2
 \theta_{\rm mix}^2,
 \notag\\
 \lambda_\phi&=\frac{1}{m_\phi},
 \label{eq:fifth}
\end{align}
where $g_{hNN}\simeq0.31m_N/v$ denotes the effective
Higgs--nucleon coupling \cite{HoferichterHiggsNucleon}
and $m_N$ is the nucleon mass.
At fixed $F$, $\epsilon$, and $\alpha$, the strength
of the Yukawa interaction increases as $m_\phi^4$,
while its range decreases as $m_\phi^{-1}$.
Laboratory searches for deviations from Newtonian
gravity can thus probe the mass range relevant
for ALP cogenesis
\cite{Kapner,Lee2020,Chen2016,MurataReview}.

The scalar couplings also allow ALP production in
stellar interiors, providing an additional energy-loss
channel \cite{HardyLasenby}.
In the light-scalar limit, neutron-star cooling
requires $|\theta_{\rm mix}|\lesssim6\times10^{-11}$
\cite{FiorilloNS}, well above the mixing angles
of interest here. 
  
In the photophobic case, the pseudoscalar coupling
to photons is strongly suppressed
\cite{CraigHookKasko,BauerNeubertThamm}.
Higgs mixing, however, induces a scalar coupling
to photons, which dominates the two-photon decay
rate in the parameter region considered here.
The decay rate is of order 
\begin{equation}
 \Gamma_{\phi\to\gamma\gamma}\sim
 \frac{\alpha_{\rm em}^2}{256\pi^3}
 \frac{m_\phi^3}{v^2}\theta_{\rm mix}^2.
 \label{eq:width}
\end{equation}
The ALP is thus stable against two-photon decay
on cosmological time scales.

\subsection{Theoretical consistency}
\label{sec:consistency}

\subsubsection{Backreaction on the Higgs sector}

Our analysis is based on the Higgs bilinear and
sphaleron rate obtained for the SM electroweak crossover.
This requires the ALP-dependent contribution to the
Higgs mass parameter to be sufficiently small.
At leading order, $M^2$ is related to the physical
ALP mass by
\begin{equation}
 M^2=
 \frac{2\epsilon}
 {\sqrt{1+2\epsilon\cos\alpha+\epsilon^2}}
 \frac{m_\phi^2F^2}{v^2}.
 \label{eq:higgscut}
\end{equation}
The condition $M^2\ll\lambda v^2$ places an
upper bound on the ALP mass at fixed $F$, $\epsilon$,
and $\alpha$.
Since the observed baryon asymmetry fixes $F/f$
at leading order for given $\epsilon$ and $\alpha$,
this bound becomes more stringent as $f$ increases.
For small $\alpha$ at fixed $\epsilon$ and $f$,
successful baryogenesis requires $F\propto\alpha^{-1}$,
and the upper bound on the ALP mass decreases
approximately linearly with $\alpha$.
This upper bound can fall below the mass required
for primordial oscillations to dominate the relic
abundance.
In our numerical analysis, we take
$M^2/(\lambda v^2)<0.1$ as a reference condition
for a SM-like electroweak crossover.
Even within this range, the ALP-induced shift of
the Higgs mass parameter can affect the baryon yield
because of the strong temperature dependence of
the sphaleron rate.

The ALP-dependent shift of the Higgs mass parameter
relative to its vacuum value is given by
\begin{equation}
 \delta\mu^2=M^2\Big(
 \cos(\theta-\alpha)
 -\cos(\theta_{\rm min}(0)-\alpha)\Big).
 \label{eq:higgsshift}
\end{equation}
At fixed dimensionless SM couplings, the Higgs
bilinear in units of $T^2$ and the sphaleron rate
in units of $T^4$ depend on the Higgs mass parameter
through its ratio to $T^2$.
The effects of the mass shift can be approximated
by the replacements
\begin{align}
 C_H(T)&\to
 \left(1+\frac{\delta\mu^2}{\lambda v^2}\right)
 C_H(T'),
 \label{eq:thermalshift}\\
 \frac{\Gamma_{\rm sph}(T)}{T^4}
 &\to\frac{\Gamma_{\rm sph}(T')}{T'^4},
 \label{eq:sphaleronshift}
\end{align}
where $T'=T(1+\delta\mu^2/(\lambda v^2))^{-1/2}$.
The Higgs mass shift has little effect on $C_H$ at
high temperatures, where $C_H$ is approximately
proportional to $T^2$, but can be important near
the electroweak crossover.
A positive $\delta\mu^2$ shifts the electroweak
crossover to higher temperatures, suppressing the
sphaleron rate at a given temperature in the
broken phase.
We determine the ALP potential minimum and the
corresponding Higgs mass shift self-consistently
at each temperature.
The baryon asymmetry is calculated from the motion
of the minimum and the sphaleron rate evaluated
at the minimum. 

The Higgs backreaction also modifies the effective
ALP mass and hence the induced oscillations.
The derivative of the effective ALP potential with
respect to $\theta$ is given by
$\Lambda^4[\sin\theta+\epsilon C_H\sin(\theta-\alpha)]$,
where $C_H$ depends on $\theta$ through the Higgs
mass shift in Eq.~\eqref{eq:higgsshift}.
Differentiating once more and evaluating at the
potential minimum gives
\begin{align}
 m_{\rm eff}^2=\frac{\Lambda^4}{F^2}
 \bigg[
 &\cos\theta+\epsilon C_H\cos(\theta-\alpha)
 \notag\\
 &+\epsilon\frac{\partial C_H}{\partial\theta}
 \sin(\theta-\alpha)
 \bigg]_{\theta=\theta_{\rm min}}.
 \label{eq:massbackreaction}
\end{align}
We calculate the induced oscillations in the
harmonic approximation by solving Eq.~\eqref{eq:q}
with the self-consistent potential minimum and
effective mass.
The last term in Eq.~\eqref{eq:massbackreaction}
also gives a correction to the zero-temperature
ALP mass.
In presenting the numerical results, we use $m_\phi$
as defined in Eq.~\eqref{eq:vacmass}.

At the benchmark point, the last term in
Eq.~\eqref{eq:massbackreaction} reduces the potential
curvature by up to about $8\%$ during the electroweak
crossover.
The ALP backreaction enhances the baryon yield
at fixed $F/f$ by about $3\%$, reducing the hierarchy
required for successful baryogenesis from
$5.4\times10^7$ to $5.2\times10^7$.
The backreaction becomes more important for larger
ALP masses and decay constants, since
$M^2\propto m_\phi^2F^2$ at fixed $\epsilon$ and $\alpha$.

The Higgs backreaction can have a larger effect
on the induced oscillations than on the baryon
asymmetry.
While the baryon yield is determined mainly by
the slow motion of the potential minimum near
sphaleron freeze-out, the induced oscillations
are sensitive to rapid changes in the motion of
the minimum during the electroweak crossover.
Even a small correction to the baryon yield can
be accompanied by a substantial change in the
abundance due to the induced oscillations.
We include the Higgs backreaction when determining
the lower mass bound from the requirement that
primordial oscillations dominate the relic abundance.

\subsubsection{Dissipation of primordial oscillations}

The survival of the primordial ALP oscillations
requires sufficiently small thermal dissipation.
The friction arising from electroweak sphaleron
processes can be suppressed by the backreaction of
the fermion asymmetries induced by the ALP motion
\cite{ImJeongLee,Domcke2020}.
Combining the ALP equation of motion with the
baryon transport equation and neglecting cosmic
expansion over an oscillation period, we obtain
the effective dissipation rate
\begin{equation}
 \Upsilon_{\rm eff}\simeq
 \frac{\Gamma_{\rm sph}}{2Tf^2}
 \frac{m_{\rm eff}^2}
 {\Gamma_B^2+m_{\rm eff}^2}.
 \label{eq:screened}
\end{equation}
In the electroweak-symmetric phase,
$\Gamma_B\gg m_{\rm eff}$ for the parameters of
interest.
The baryon density follows the changes in the
ALP velocity, suppressing the net free-energy bias
and hence the dissipation of the coherent oscillations.

During the adiabatic evolution, thermal dissipation
reduces the comoving number of coherent ALPs by
a factor $\exp(-\int dt\,\Upsilon_{\rm eff})$.
Using the upper bound
$\Upsilon_{\rm eff}\leq6T^2m_{\rm eff}/(79N_gf^2)$
from Eq.~\eqref{eq:screened} and the relation
$m_{\rm eff}/H\simeq T_{\rm osc}/T$ in the
thermal-mass regime, we obtain
\begin{equation}
 \int_{t_{\rm osc}}^{t_{\rm EW}}
 dt\,\Upsilon_{\rm eff}
 \lesssim
 \frac{6T_{\rm osc}^2}{79N_gf^2}.
 \label{eq:dampingbound}
\end{equation}
For the benchmark with $T_{\rm osc}\simeq150\,{\rm TeV}$
and $f\simeq4.6\times10^5\,{\rm GeV}$,
the right-hand side is about $3\times10^{-3}$.
The contribution from the broken phase is much
smaller.
Electroweak dissipation has a negligible effect
on the primordial abundance for this benchmark
within the regime of validity of the effective
anomaly interaction.

The response of the baryon density also modifies
the kinetic term of the ALP.
In the limit $m_{\rm eff}\ll\Gamma_B$,
the fractional correction to the kinetic term is
of order $12T^2/(79N_gf^2)$.
For the benchmark considered above,
the correction is about $0.5\%$ at the onset of
oscillations and decreases as the Universe cools.
The relevant charge susceptibilities and relaxation
rates depend on which SM reactions are in chemical
equilibrium \cite{Domcke2020}, but electroweak
dissipation is suppressed when the charge densities
adjust rapidly to the ALP velocity.

Dissipation through the ALP--Higgs coupling is also
negligible owing to the small coupling strength
$M^2/F\sim10^{-11}\,{\rm GeV}$.
A relaxation-time estimate gives a dissipation rate
of order $(M^2/F)^2/\Gamma_H$ for a dimensionless
Higgs-bilinear susceptibility of order unity,
where $\Gamma_H$ denotes the relaxation rate of
the Higgs bilinear in the thermal plasma.
For $\Gamma_H\sim1\,{\rm GeV}$, the dissipation
rate is about eight orders of magnitude smaller
than the Hubble rate near the electroweak scale.

\subsubsection{Validity of the effective description}

The effective anomaly interaction used in the
above analysis is valid at temperatures well below
the masses of the particles generating it.
If these particles are lighter than $T_{\rm osc}$,
they can be thermally populated when the ALP begins
to oscillate, and their interactions with the ALP
must also be taken into account.

An illustrative realization involves two color-singlet
vectorlike fermions, an $SU(2)_L$ doublet with
hypercharge $-1/2$ and an $SU(2)_L$ singlet with
hypercharge $-1$, whose mass terms carry opposite
ALP-dependent phases $e^{\pm i\phi/f}$.
Their contributions to the electromagnetic anomaly
cancel, while the doublet contributes to the weak
anomaly, giving $c_Y=-1$ after integrating out
the fermions.
If these fermions decay promptly into SM particles,
their masses can be of order $2\,{\rm TeV}$, consistent
with collider bounds \cite{ATLASVLL} and well below
$T_{\rm osc}$.

\begin{figure*}[t]
\centering
\includegraphics[width=0.49\textwidth]{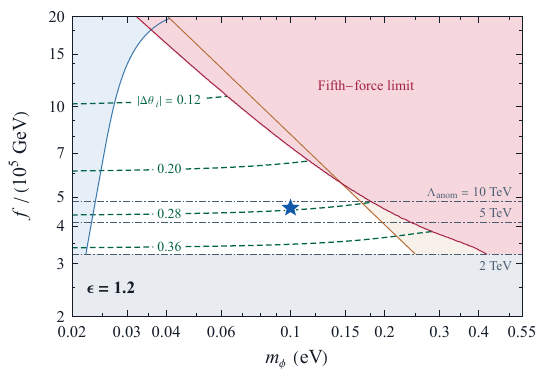}
\hfill
\includegraphics[width=0.49\textwidth]{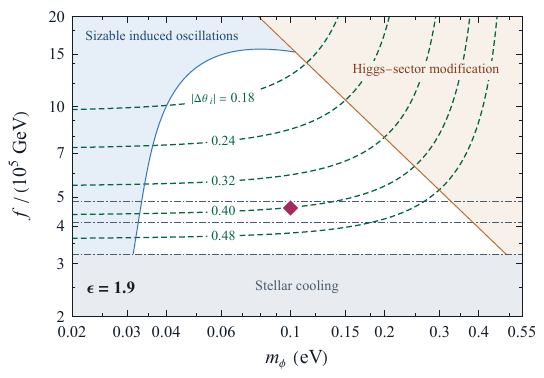}
\caption{Parameter space for ALP cogenesis in the
$(m_\phi,f)$ plane for $\alpha=2.4$ and
$\epsilon=1.2$ (left) and $1.9$ (right).
The decay constant $F$ is fixed by the observed baryon
asymmetry, including ALP backreaction on the Higgs sector.
The dashed contours show the initial misalignment angle
$|\Delta\theta_i|$ required to produce the observed
dark matter abundance from primordial oscillations,
assuming $T_i\gg T_{\rm osc}$.
The blue and orange regions indicate sizable induced
oscillations and Higgs-sector modification, with the
boundaries determined using the reference values
$\Omega_{\phi,\rm forc}/\Omega_{\phi,\rm hom}=0.01$
and $M^2/(\lambda v^2)=0.1$, respectively.
The contours in these regions are shown for reference.
The red region in the left panel is excluded by
laboratory searches for Yukawa forces.
The gray region is excluded by stellar cooling for
$\Lambda_{\rm anom}=2\,{\rm TeV}$, with the other
horizontal lines showing the bounds for $5$ and
$10\,{\rm TeV}$.
The star denotes the benchmark in Table~\ref{tab:benchmarks}
and the diamond the corresponding point for $\epsilon=1.9$.}
\label{fig:viable}
\end{figure*}

Through chiral and baryon-number rotations, the
interactions responsible for the electroweak anomaly
can be written as
\begin{equation}
 \mathcal L=
 \frac{\partial_\mu\phi}{f}J^\mu,
\end{equation}
where $J^\mu$ is a linear combination of the SM
baryon current and the axial currents of the heavy
fermions, with coefficients of magnitude $1/N_g$
and $1/2$, respectively.
In the linear charge-relaxation approximation,
the dissipation rate satisfies
\begin{equation}
 \Upsilon_{\rm eff}\leq
 \frac{\chi_Jm_{\rm eff}}{2f^2},
 \label{eq:uvdamping}
\end{equation}
where $\chi_J$ is the equilibrium susceptibility
associated with $J^0$.
Including the contributions from the SM baryon
current and the heavy fermions gives
$\chi_J\lesssim0.33T^2$ in the free relativistic limit.
Since the integral is dominated by high temperatures,
we use $m_{\rm eff}/H\simeq T_{\rm osc}/T$ to obtain
\begin{equation}
 \int_{t_{\rm osc}}^{t_{\rm EW}}
 dt\,\Upsilon_{\rm eff}
 \lesssim
 0.17\left(\frac{T_{\rm osc}}{f}\right)^2.
 \label{eq:uvdampingbound}
\end{equation}
For $T_{\rm osc}\simeq150\,{\rm TeV}$ and
$f\simeq4.6\times10^5\,{\rm GeV}$,
dissipation reduces the primordial abundance by
at most about $2\%$, while the fractional correction
to the ALP kinetic term at the onset of oscillations
is bounded by about $4\%$.
The primordial oscillations can survive in this
realization even when the anomaly matching scale
lies well below the oscillation temperature.

At temperatures well above their masses, the heavy
fermions contribute $10.5$ to both $g_*$ and $g_{*s}$,
leaving their ratio nearly unchanged.
The primordial abundance in Eq.~\eqref{eq:relic}
is insensitive to this change at leading order.
We assume that the fermions decay through
shift-symmetry-preserving interactions before the
electroweak crossover without significant entropy
production.
In the benchmark calculations below, we use the SM
values of $g_*$ and $g_{*s}$ and neglect the thermal
correction to the ALP kinetic term from the heavy fermions.

The early onset of ALP oscillations requires the
effective ALP--Higgs interaction to remain valid
well above the electroweak scale.
The cutoff scale of this effective interaction is
in general independent of the anomaly matching
scale $\Lambda_{\rm anom}$.
Our calculation in Sec.~\ref{sec:onset} assumes
that $T_i$ lies well below this cutoff scale and
that both contributions to the ALP potential are
already present at $T_i$.
If the potential terms originate from hidden
confining gauge sectors, their formation depends
on the temperatures of the respective sectors,
which may differ from the SM temperature.
For given potential parameters and initial
misalignment, the primordial abundance is
insensitive to the formation temperatures provided
that both potential terms are established well
before oscillations begin.

The electroweak anomaly scale $f$ need not coincide
with the scale of spontaneous breaking of the
global symmetry associated with the ALP.
Even if this scale is of order $f$, the symmetry
restoration temperature depends on the scalar
potential and its couplings to the thermal plasma.
The evolution of the symmetry-breaking fields during
and after inflation is also model dependent.
We assume that the underlying global symmetry is
spontaneously broken during inflation and is not
restored thereafter, and that the sectors generating
the ALP potential do not significantly affect the
expansion or entropy history of the Universe.

Closing the Higgs lines in the ALP--Higgs interaction
generates a Higgs-independent contribution to the
ALP potential at one loop.
Its size depends on the UV completion and can be
much larger than the vacuum potential required
in our scenario.
Even when the cutoff dependence is only logarithmic,
finite threshold corrections need not be small.
Large corrections would pose a radiative naturalness
problem analogous to the gauge hierarchy problem.
We take the renormalized coefficients of the ALP
potential as inputs, assuming that potentially
large corrections are kept under control in the
UV completion, possibly through the mechanism
stabilizing the electroweak scale.

\subsection{Cogenesis parameter space}
\label{sec:viable}

For given $m_\phi$, $f$, $\epsilon$, and $\alpha$,
we determine the decay constant $F$ from the observed
baryon asymmetry, including the ALP backreaction on
the Higgs sector.
In the regime where primordial oscillations dominate
the relic abundance, the observed dark matter
abundance fixes $|\Delta\theta_i|$.
Stellar cooling places a lower bound on $f$.
For given $f$ and relative potential parameters,
we focus on the mass range in which primordial
oscillations dominate the relic abundance and
the electroweak crossover remains SM-like.
Laboratory searches for Yukawa forces provide
an independent constraint on the parameter space.

Figure~\ref{fig:viable} shows the parameter space
for ALP cogenesis in the $(m_\phi,f)$ plane for
$\epsilon=1.2$ and $1.9$ at $\alpha=2.4$.
In the absence of ALP backreaction on the Higgs
sector, the hierarchy $F/f$ required for successful
baryogenesis is minimized near $\epsilon\simeq2$,
as follows from Eq.~\eqref{eq:BGapprox}.
In both panels, we take $M^2/(\lambda v^2)<0.1$
and $\Omega_{\phi,\rm forc}/\Omega_{\phi,\rm hom}<0.01$
as reference conditions for a SM-like electroweak
crossover and primordial-oscillation dominance,
respectively.

These conditions define the parameter region
of interest rather than observational exclusion bounds.
In the blue region, the induced oscillations and their
interference with the primordial oscillations can
significantly affect the relic abundance.
In the orange region, a more careful treatment of
the ALP backreaction on the Higgs sector is required.
The contours of $|\Delta\theta_i|$ obtained from the
primordial abundance alone are continued into these
regions for reference.

As shown in the right panel of Fig.~\ref{fig:higgs},
the angular velocity of the potential minimum near
sphaleron freeze-out is larger for $\epsilon=1.9$
than for $\epsilon=1.2$.
Successful baryogenesis requires a correspondingly
smaller hierarchy $F/f$.
At fixed $f$, the observed dark matter abundance
can then be accounted for with a larger initial
misalignment angle.
The requirement of a SM-like electroweak crossover
allows larger ALP masses for $\epsilon=1.9$,
while primordial oscillations can dominate the
relic abundance down to smaller masses for
$\epsilon=1.2$ owing to the suppression of the
induced oscillations.

The fifth-force constraint also depends on the
relative potential parameters through the
baryogenesis condition.
Using Eq.~\eqref{eq:BGapprox} in the absence of
ALP backreaction on the Higgs sector, we obtain
\begin{align}
&& \left( \frac{f}{10^5\,{\rm GeV}} \right)
 \left(\frac{m_\phi}{0.1\,{\rm eV}}\right)^2 
\qquad\qquad\qquad\qquad\qquad\,\,
\notag\\ 
&& \lesssim\, 
 4.8\left(\frac{\alpha_5^{\rm lim}}{10^6}\right)^{1/2}
\frac{1+2\epsilon\cos\alpha+\epsilon^2}
{1+1.02\epsilon\cos\alpha+0.26\epsilon^2},
 \label{eq:fifthforcebound}
\end{align}
where $\alpha_5^{\rm lim}$ is the experimental
upper bound on the Yukawa force strength at
$\lambda_\phi=1/m_\phi$.
For $\alpha=2.4$, the upper bound on $f$ at fixed
$m_\phi$ increases by a factor of about $2.5$ as
$\epsilon$ increases from $1.2$ to $1.9$.
As shown in Fig.~\ref{fig:viable}, the fifth-force
constraint further restricts the parameter region
of interest at large $f$ for $\epsilon=1.2$.
For $\epsilon=1.9$, it does not further restrict
the region satisfying the two reference conditions
and is therefore not shown.

For the representative benchmark in
Table~\ref{tab:benchmarks}, we take
$(\epsilon,\alpha)=(1.2,2.4)$,
$m_\phi=0.1\,{\rm eV}$, and
$F=2.4\times10^{13}\,{\rm GeV}$.
As discussed in Sec.~\ref{sec:forced}, the effect
of the induced oscillations on the relic abundance
is negligible for these parameters.
Including the ALP backreaction on the Higgs sector,
the observed baryon asymmetry requires
$f\simeq4.6\times10^5\,{\rm GeV}$.
The observed dark matter abundance requires
$|\Delta\theta_i|\simeq0.28$ for $T_i\gg T_{\rm osc}$,
with an oscillation temperature of about $150\,{\rm TeV}$.

For this value of $f$, the leading-logarithmic
red-giant cooling bound in Eq.~\eqref{eq:electron}
requires $\Lambda_{\rm anom}\lesssim8\,{\rm TeV}$.
We take $\Lambda_{\rm anom}=2\,{\rm TeV}$,
consistent with the heavy fermion masses in the
illustrative realization discussed in
Sec.~\ref{sec:consistency}.
The cooling bound is then
$f\gtrsim3.2\times10^5\,{\rm GeV}$.
The modification of the Higgs sector is small
at the benchmark point, with
$M^2/(\lambda v^2)\simeq0.036$.
At fixed $F$, $\epsilon$, and $\alpha$ as in the
benchmark, the condition $M^2/(\lambda v^2)<0.1$
gives $m_\phi\lesssim0.17\,{\rm eV}$.

At the benchmark point, ALP--Higgs mixing induces
a Yukawa force with $\alpha_5\simeq4.3\times10^5$
and $\lambda_\phi\simeq2\,\mu{\rm m}$.
The experimental upper bound on $\alpha_5$ at this
interaction range is of order $10^6$, as shown in
Fig.~4 of Ref.~\cite{Chen2016}.
The predicted force strength is within a factor of
a few of this bound and can be probed by improved
searches for deviations from Newtonian gravity
at micrometer distances.

\begin{table}[t]
\caption{A representative benchmark for ALP cogenesis.
The baryon asymmetry and induced abundance are
calculated including ALP backreaction on the Higgs
sector.
We take $g_*=g_{*s}=106.75$ and determine the initial
misalignment angle from the observed dark matter
abundance assuming primordial-oscillation dominance
in the limit $T_i\gg T_{\rm osc}$.
The last row gives an upper estimate of the induced
abundance relative to the primordial abundance for
$T_i=5T_{\rm osc}$.}
\label{tab:benchmarks}
\vspace{5pt}
\centering
\begin{tabular}{@{\hspace{5pt}}l@{\hspace{12pt}}c@{\hspace{5pt}}}
\hline\hline
Quantity & Value \\
\hline
$(\epsilon,\alpha)$
& $(1.2,2.4)$ \\
$m_\phi$
& $0.1\,\mathrm{eV}$ \\
$F$
& $2.4\times10^{13}\,\mathrm{GeV}$ \\
$f$
& $4.6\times10^5\,\mathrm{GeV}$ \\
$\Lambda_{\rm anom}$
& $2.0\,\mathrm{TeV}$ \\
$F/f$
& $5.2\times10^7$ \\
$|\Delta\theta_i|$
& $0.28$ \\
$T_{\rm osc}$
& $150\,\mathrm{TeV}$ \\
$M^2/(\lambda v^2)$
& $0.036$ \\
$|\theta_{\rm mix}|$
& $1.5\times10^{-13}$ \\
$\alpha_5$
& $4.3\times10^5$ \\
$\lambda_\phi$
& $2.0\,\mu\mathrm{m}$ \\
$\Omega_{\phi,\rm forc}/\Omega_{\phi,\rm hom}$
& $\lesssim10^{-5}$ \\
\hline\hline
\end{tabular}
\end{table}

\subsection{Cosmological implications}
\label{sec:thermalrelic}

The electroweak anomaly interaction also produces
relativistic ALPs in the early Universe.
In the electroweak-symmetric phase below the anomaly
matching scale, the production rate per equilibrium
ALP is approximately given by
\cite{SalvioStrumiaXue,JeongJKPS}
\begin{equation}
 \Gamma_{\rm th}\sim
 3\times10^{-6}\frac{T^3}{f^2}.
 \label{eq:thermalrate}
\end{equation}
For the values of $f$ considered here, this rate
is much larger than the Hubble rate at temperatures
of a few hundred GeV, bringing relativistic ALPs
into thermal equilibrium with the SM plasma.
As discussed in Sec.~\ref{sec:consistency},
thermalization of relativistic ALPs does not imply
efficient dissipation of the coherent ALP oscillations.
The contribution of the ALP--Higgs interaction to
thermal ALP production is negligible owing to the
large decay constant $F$.

The $Z\gamma\phi$ coupling remains nonzero in the
photophobic case.
Neglecting the ALP mass, the partial decay width
is given by~\cite{BauerNeubertThamm}
\begin{equation}
 \Gamma_{Z\to\gamma\phi}\simeq
 \frac{\alpha_{\rm em}^2m_Z^3}
 {384\pi^3f^2s_W^2c_W^2}.
 \label{eq:Zdecay}
\end{equation}
The inverse decay $\gamma\phi\to Z$ keeps
relativistic ALPs in thermal equilibrium after
the electroweak crossover.
Neglecting quantum statistical factors in the
collision term, the corresponding thermal
relaxation rate is
\begin{equation}
 \Gamma_{\rm ID}\simeq
 \frac{3}{2\zeta(3)}
 \left(\frac{m_Z}{T}\right)^2
 K_1\left(\frac{m_Z}{T}\right)
 \Gamma_{Z\to\gamma\phi},
 \label{eq:inversedecay}
\end{equation}
where $K_1$ is the modified Bessel function of
the second kind.
The rate decreases exponentially at temperatures
well below $m_Z$, leading to the decoupling of
relativistic ALPs.

From the condition $\Gamma_{\rm ID}\simeq H$,
we estimate the decoupling temperature to be
\begin{equation}
 T_{\rm dec}\sim8\text{--}15\,{\rm GeV}
 \label{eq:thermaldec}
\end{equation}
for $f=4\times10^5$--$2\times10^6\,{\rm GeV}$,
with $T_{\rm dec}\simeq8\,{\rm GeV}$ for the benchmark
considered above.
We neglect off-shell scattering processes and
the radiatively induced ALP--fermion interactions
in this estimate.
Using the SM equation of state of
Ref.~\cite{SaikawaShirai}, we obtain
$g_{*s,\rm dec}\simeq80$ throughout this temperature
interval.

For ALPs decoupling while relativistic, the contribution
to $N_{\rm eff}$ in the relativistic regime and the
present relic abundance are given by
\begin{align}
 \Delta N_{\rm eff}
 &\simeq\frac{4}{7}
 \left(\frac{10.75}{g_{*s,\rm dec}}\right)^{4/3}
 \simeq0.04,
 \label{eq:Neff}\\
 \Omega_{\phi,\rm th}h^2
 &\simeq\frac{45\zeta(3)}{2\pi^4g_{*s,\rm dec}}
 \frac{m_\phi s_0}{\rho_c/h^2}
 \simeq10^{-4}
 \left(\frac{m_\phi}{0.1\,{\rm eV}}\right),
 \label{eq:thermalprediction}
\end{align}
where the numerical values are obtained for
$g_{*s,\rm dec}\simeq80$.
Since $g_{*s,\rm dec}$ varies little over the range
of $f$ considered here, $\Delta N_{\rm eff}$ depends
only weakly on $f$ and is nearly independent of
the parameters determining the primordial relic
abundance.
Thermal ALPs constitute only a small fraction of
the present dark matter density for sub-eV masses,
but provide a potentially observable contribution
to the radiation density of the early Universe.
For comparison, a sensitivity of
$\sigma(N_{\rm eff})\simeq0.014$ has been forecast
for the proposed CMB-HD survey combined with
DESI BAO measurements~\cite{MacInnis:2023mbz}.
The thermal ALPs eventually become nonrelativistic,
however, and their cosmological effects depend on
both their mass and temperature rather than on
$\Delta N_{\rm eff}$ alone~\cite{Xu:2021rba}.

The primordial ALP abundance also constrains the
inflationary scale through CDM isocurvature
perturbations.
If the underlying global symmetry is spontaneously
broken during inflation and is not restored thereafter,
an ALP light during inflation acquires nearly
scale-invariant angular fluctuations.
Assuming the same decay constant $F$ during inflation
and negligible evolution of the superhorizon
fluctuations before $T_i$, we have
$\delta\theta_i\simeq H_{\rm inf}/(2\pi F)$,
where $H_{\rm inf}$ is the Hubble rate during inflation.
Since the primordial abundance is proportional to
$\Delta\theta_i^2$, its fractional density perturbation
is given by $2\delta\theta_i/\Delta\theta_i$.
When primordial ALP oscillations account for the
observed dark matter abundance, the CDM isocurvature
power spectrum is given by
\begin{equation}
 \mathcal P_{\rm iso}\simeq
 \left(\frac{H_{\rm inf}}{\pi F\Delta\theta_i}\right)^2.
 \label{eq:isocurvature}
\end{equation}
The thermal Higgs potential reduces the primordial
abundance without suppressing its fractional density
perturbation at fixed $F$ and $\Delta\theta_i$.

For the primordial oscillations to account for
the observed dark matter abundance,
Eq.~\eqref{eq:relic} requires
$F|\Delta\theta_i|\simeq6.6\times10^{12}\,{\rm GeV}$
for the benchmark considered above.
Assuming negligible baryon isocurvature, the Planck
constraint on uncorrelated, scale-invariant CDM
isocurvature perturbations~\cite{PlanckInflation}
gives
\begin{equation}
 H_{\rm inf}\lesssim
 1.9\times10^8\,{\rm GeV}
 \left(\frac{F|\Delta\theta_i|}
 {6.6\times10^{12}\,{\rm GeV}}\right).
 \label{eq:inflationbound}
\end{equation}
A relatively low inflationary Hubble scale is
required under these assumptions.

\section{Conclusions}
\label{sec:conclusions}

We have shown that ALP cogenesis is possible without
additional dissipation once thermal Higgs fluctuations
are taken into account.
The thermal potential reduces the primordial ALP
abundance by advancing the onset of oscillations
rather than by damping them.
When the thermal contribution dominates at the onset
of oscillations, the primordial ALP yield is approximately
inversely proportional to the vacuum ALP mass, provided
that the subsequent evolution of the oscillations is
adiabatic and dissipation is negligible.
The primordial relic abundance is thus independent of
the mass at leading order for fixed decay constant,
initial misalignment angle, and relative potential
parameters.
This allows substantially larger initial misalignment
angles at fixed decay constant without overproducing
dark matter.
These results assume that the ALP potential is
established well before oscillations begin.

For a nontrivial relative phase between the two
contributions to the ALP potential, both thermal
Higgs fluctuations and the Higgs condensate contribute
to the motion of the potential minimum as the
Universe cools.
The slow motion of the ALP following the minimum
near sphaleron freeze-out drives spontaneous electroweak
baryogenesis, while primordial ALP oscillations can
account for the observed dark matter abundance.
Baryon production is enhanced when the two potential
terms are comparable in size near sphaleron freeze-out.
When primordial oscillations dominate the relic
abundance and the slow motion determines the baryon
asymmetry, the two observed abundances fix
$F|\Delta\theta_i|$ and $F/f$, respectively, at leading
order for given relative potential parameters.

The ALP mass itself is not fixed by these conditions
at leading order.
For sufficiently light ALPs, the abundance induced
during the electroweak crossover alone can exceed
the observed dark matter abundance.
The lower mass boundary for primordial-oscillation
dominance is sensitive to the detailed temperature
evolution of the Higgs bilinear, including the ALP
backreaction on the Higgs sector.
At fixed $F$ and relative potential parameters,
heavier ALPs lead to larger modifications of the
Higgs sector, and the requirement of a SM-like
electroweak crossover limits the mass range
considered here.
Laboratory searches for Yukawa forces provide an
independent constraint on the parameter space.
For a photophobic ALP with $(\epsilon,\alpha)=(1.2,2.4)$
and $f\simeq4.6\times10^5\,{\rm GeV}$,
our reference conditions select a mass range
of approximately $0.025$--$0.17\,{\rm eV}$.
Both observed abundances can be reproduced at
$m_\phi=0.1\,{\rm eV}$ for
$F\simeq2.4\times10^{13}\,{\rm GeV}$ and
$|\Delta\theta_i|\simeq0.28$.

ALP--Higgs mixing induces a Yukawa force with a
micrometer-scale range.
At the benchmark point, its strength is only a factor
of a few below the laboratory upper bound.
Thermally produced ALPs also contribute
$\Delta N_{\rm eff}\simeq0.04$ while relativistic,
which may be probed by future CMB measurements.
If the ALP is light during inflation and the underlying
global symmetry remains spontaneously broken during
and after inflation, CDM isocurvature constraints
imply an upper bound of order $10^8\,{\rm GeV}$
on the inflationary Hubble scale under the assumptions
discussed above.

\begin{acknowledgments}
This work was supported by the Financial Supporting Project of 
Long-term Overseas Dispatch of PNU's Tenure-track Faculty, 2023.
\end{acknowledgments}

\bibliography{ALP-cogenesis}

\end{document}